\pdfoutput=1
\documentclass[11pt,letterpaper]{article}

\usepackage[margin=0.9in]{geometry}
\usepackage[T1]{fontenc}
\usepackage[utf8]{inputenc}
\usepackage{lmodern}
\usepackage{microtype}
\usepackage{amsmath,amssymb}
\usepackage{graphicx}
\usepackage{booktabs}
\usepackage{tabularx}
\usepackage{multirow}
\usepackage{array}
\usepackage{xcolor}
\usepackage[numbers,super,sort&compress]{natbib}
\usepackage[labelfont=bf,font=small]{caption}
\usepackage{setspace}
\usepackage{enumitem}
\usepackage{placeins}
\usepackage{titlesec}
\usepackage{hyperref}

\hypersetup{
  colorlinks=true,
  linkcolor=blue!55!black,
  citecolor=blue!55!black,
  urlcolor=blue!55!black,
  pdftitle={CoRAgent: Evidence-Driven Transition-State Search and Mechanistic Inference},
  pdfauthor={Jihang Zhai, Yuhao Chen, Danyang Xiong, Yueqing Zhang, Yaru Shi, Lianrui Hu, Xiao He}
}

\titleformat{\section}{\large\bfseries\raggedright}{\thesection}{0.6em}{}
\titleformat{\subsection}{\normalsize\bfseries\raggedright}{\thesubsection}{0.5em}{}
\titlespacing*{\section}{0pt}{1.4em plus 0.3em minus 0.2em}{0.5em}
\titlespacing*{\subsection}{0pt}{1.0em plus 0.2em minus 0.1em}{0.35em}

\makeatletter
\renewcommand\@biblabel[1]{(#1)}
\makeatother
\newcommand{\kcal}{\text{kcal mol}^{-1}}
\newcommand{\cm}{\text{cm}^{-1}}
\newcommand{\ang}{\text{\AA}}
\newcommand{\sval}{\langle S^2 \rangle}
\newcommand{\Rrad}{\text{R}{\bullet}}
\newcommand{\HOtwo}{\text{HO}_2{\bullet}}
\newcommand{\tOtwo}{{}^3\text{O}_2}

\begin{document}

\begin{center}
  \rule{\textwidth}{1.2pt}\par
  \vspace{0.7em}
  {\Large\bfseries CoRAgent: Evidence-Driven Transition-State Search and Mechanistic Inference\par}
  \vspace{0.6em}
  {\normalsize
    Jihang~Zhai\textsuperscript{1},
    Yuhao~Chen\textsuperscript{1},
    Danyang~Xiong\textsuperscript{1},
    Yueqing~Zhang\textsuperscript{1},
    Yaru~Shi\textsuperscript{1},
    Lianrui~Hu\textsuperscript{1,*},
    and Xiao~He\textsuperscript{1,2,3,*}\par}
  \vspace{0.45em}
  {\footnotesize\itshape
    \textsuperscript{1}Shanghai Engineering Research Center of Molecular Therapeutics and New Drug Development, Shanghai Frontiers Science Center of Molecule Intelligent Syntheses, School of Chemistry and Molecular Engineering, East China Normal University, Shanghai 200062, China\\
    \textsuperscript{2}Anhui Provincial Key Laboratory of Advanced Catalysis and Energy Materials, Anhui Ultra High Molecular Weight Polyethylene Fiber Engineering Research Center, School of Chemistry and Chemical Engineering, Anqing Normal University, Anqing 246133, China\\
    \textsuperscript{3}New York University--East China Normal University Center for Computational Chemistry, New York University Shanghai, Shanghai 200062, China\par}
  \vspace{0.35em}
  {\footnotesize
    \textsuperscript{*}Corresponding authors:
    Lianrui~Hu (\href{mailto:lrhu@chem.ecnu.edu.cn}{lrhu@chem.ecnu.edu.cn}, ORCID: \href{https://orcid.org/0000-0002-4044-5640}{0000-0002-4044-5640});
    Xiao~He (\href{mailto:xiaohe@phy.ecnu.edu.cn}{xiaohe@phy.ecnu.edu.cn}, ORCID: \href{https://orcid.org/0000-0002-4199-8175}{0000-0002-4199-8175}).\par}
  \vspace{0.5em}
  \rule{\textwidth}{0.5pt}\par
\end{center}
\vspace{0.2em}

\begin{abstract}
\noindent
Elucidating chemical reaction mechanisms and predicting selectivity and competing pathways from first principles requires systematic exploration of reactant conformations, transition states, and intermediates on complex potential energy surfaces, coupled with dynamic revision of mechanistic hypotheses in response to computational feedback. Here we introduce \textbf{CoRAgent} (Computational Research Agent), a large language model (LLM)-driven framework for reaction mechanism investigation. Guided by accumulated evidence in a structured Research Memory, the LLM proposes and iteratively refines mechanistic hypotheses, invokes quantum chemical software through modular Scientific Skills, and automatically verifies stationary-point character, reaction-path connectivity, and electronic-state consistency to autonomously plan subsequent calculations. We evaluate CoRAgent across three complementary reaction systems spanning distinct mechanistic challenges: the multi-orientation concerted Diels--Alder cycloaddition of 1,3-butadiene and propene (DA001), the stepwise cycloaddition of BF$_3$-activated benzofuran-3-carbaldehyde with 1,3-dimethoxybutadiene involving a shallow-well zwitterionic intermediate and functional-dependent rate-determining transition state (DA002), and the spin-state competition between triplet hydrogen-atom transfer (HAT) and singlet C--O coupling of a $\beta$-keto carbon radical with $\HOtwo$ (H001). At the M06-2X/6-31G(d,p) level, CoRAgent autonomously executes pathway localization, competitive-mechanism elimination, and electronic-structure diagnostics across all three systems. Independent runs driven by two distinct LLM models for each case recover identical stationary-point topologies with relative electronic energy differences below $0.1~\kcal$ for every common stationary point along the primary reaction pathways. These results demonstrate that CoRAgent effectively transforms quantum chemical feedback into adaptive research decisions, establishing a general, reproducible paradigm for autonomous exploration of complex reaction mechanisms.

\vspace{0.45em}
\noindent\textbf{Keywords:} CoRAgent; scientific agents; transition-state search; reaction mechanisms; quantum chemistry; reproducibility
\end{abstract}
\vspace{0.2em}

\section{Introduction}

Transition states are the pivotal stationary points linking molecular structure to chemical reactivity. Explanations of reaction rates, stereoselectivity, and competing pathways rely on a small set of chemically well-defined structures on the potential energy surface (PES): reactant complexes, transition states, intermediates, and products. Transition-state localization rests on mature algorithmic foundations, including gradient- and Hessian-based saddle-point optimization, synchronous transit methods (QST2/QST3), climbing-image nudged elastic band (CI-NEB) path optimization, and intrinsic reaction coordinate (IRC) path following.\cite{baker1986,peng1993,henkelman2000,hratchian2004,gonzalez1989} Even for a single bond-forming event, reactant conformation, fragment orientation, electronic spin state, and environmental effects can alter candidate pathways; reliable mechanistic inference therefore requires simultaneous verification of imaginary-frequency vibrational modes, path connectivity, and endpoint molecular identities.

Beyond local path optimization, automated reaction discovery methods extend exploration to reaction networks and low-energy chemical space. Graph-based reaction search and growing-string methods systematically generate candidate elementary reactions and connecting pathways, while context-driven reaction-network exploration couples local transition-state searches with adaptive path selection.\cite{zimmerman2015,zimmerman2013,simm2017} These approaches have been successfully applied to complex radical chemistries and multistep reaction mechanisms, and automated conformer-sampling tools enable low-cost large-scale prescreening.\cite{grambow2018,pracht2020} Nevertheless, in most practical studies, diagnosing calculation failures---such as saddle-point drift or premature IRC termination---and revising chemical hypotheses accordingly remain manual tasks performed by human experts.

Workflow platforms such as AiiDA and FireWorks effectively schedule calculations, archive inputs and outputs, and preserve data provenance,\cite{pizzi2016,jain2015} yet execute predefined computational graphs: when an imaginary frequency mode deviates from the target reaction coordinate, an IRC integration aborts on a flat PES, or spin contamination emerges, modifying the mechanistic hypothesis or search strategy still requires human intervention. Recent agentic systems such as Coscientist and ChemCrow demonstrated that large language models (LLMs) can invoke external tools, decompose chemical tasks, and autonomously plan experimental or computational steps.\cite{boiko2023,bran2024} A recent review summarizes the progress of LLM-based autonomous agents across chemistry,\cite{ramos2025} and El Agente applies LLM agents to setting up, running, and analyzing quantum chemistry workflows.\cite{zou2025} However, enabling LLM agents to conduct rigorous autonomous mechanistic studies poses three core scientific challenges: maintaining strict atom-mapping and reaction-coordinate consistency across multistep pathways and multiple intermediates; translating physicochemical and numerical feedback from quantum chemical calculations into real-time revisions of mechanistic hypotheses; and reliably distinguishing concerted versus stepwise mechanisms, shallow-well intermediates, and competing pathways on different spin surfaces without prior knowledge of the answer.

To address these challenges, CoRAgent organizes mechanistic investigation into an evidence-driven closed loop of hypothesis formulation, computational verification, and diagnostic refinement. Guided by the evolving state recorded in Research Memory, the LLM proposes testable mechanistic hypotheses, executes quantum chemical calculations via Scientific Skills, and uses embedded physicochemical checks to separate validated stationary points from anomalous outputs that warrant initial-geometry reconstruction, algorithmic adjustment, or alternative-hypothesis testing. We evaluate this design on three complementary benchmarks: the cycloaddition of 1,3-butadiene and propene (DA001), probing multi-orientation concerted saddle points and elimination of a stepwise diradical route; the BF$_3$-activated cycloaddition of benzofuran-3-carbaldehyde with 1,3-dimethoxybutadiene (DA002), probing stepwise pathway discovery, intermediate electronic structure, and functional dependence of the rate-determining transition state; and the reaction of a $\beta$-keto carbon radical with $\HOtwo$ (H001), probing competition between triplet hydrogen-atom transfer (HAT) and singlet C--O coupling.

\section{Methods}

\subsection{Framework Architecture and Workflow}

\begin{figure}[htbp]
  \centering
  \includegraphics[width=\textwidth]{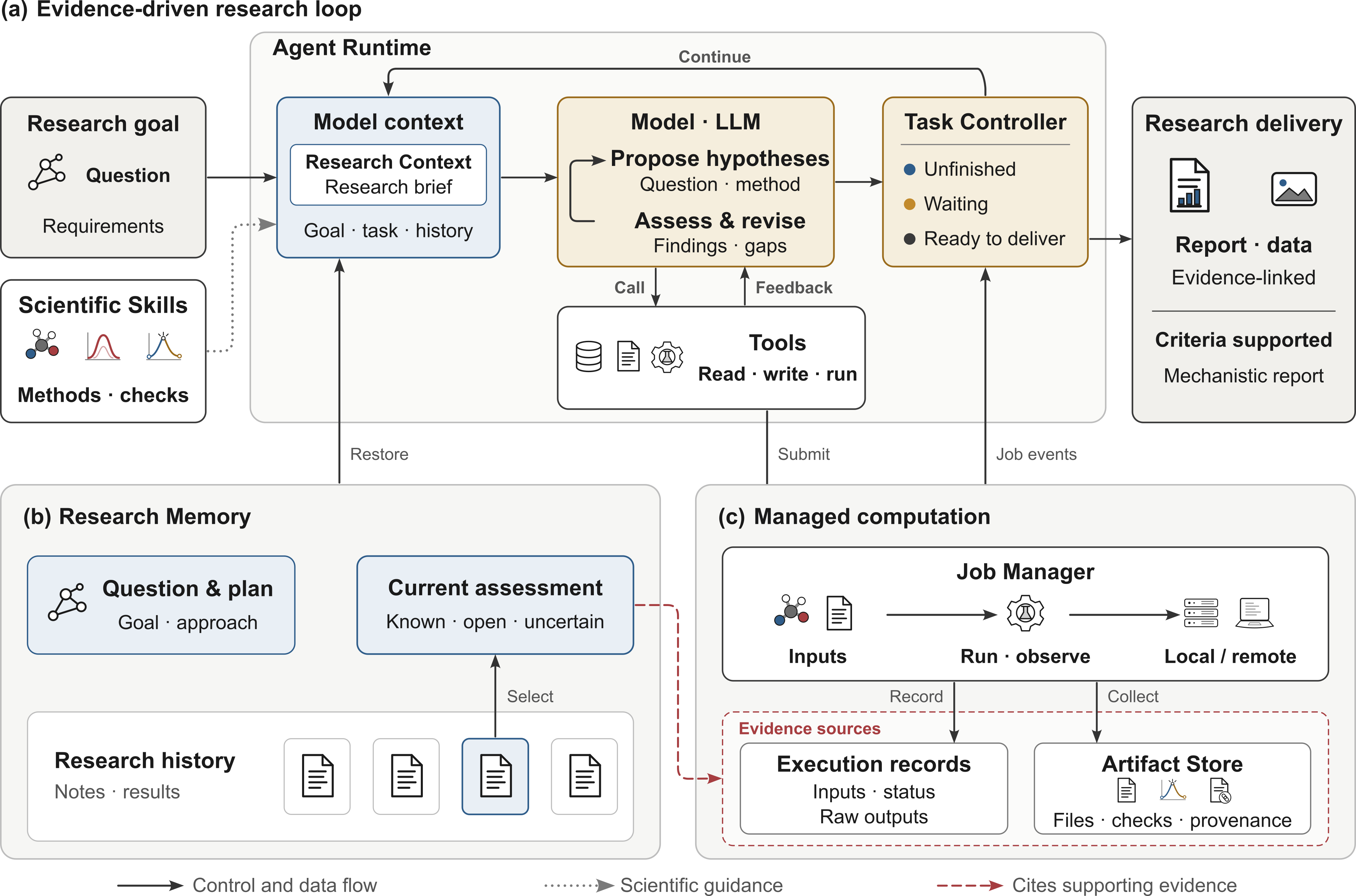}
  \caption{Research architecture of CoRAgent. (a) Evidence-driven research loop; (b) Research Memory integrating the research question, plan, execution history, and current assessment; (c) Managed computation, where the Job Manager executes quantum chemical calculations on local or remote resources and archives raw outputs and provenance records. Solid arrows indicate control and data flow, dotted arrows denote methodological constraints provided by Scientific Skills, and the red dashed arrow represents evidence citations linking the current assessment to execution records and archived artifacts.}
  \label{fig:framework}
\end{figure}

The overall architecture of CoRAgent is illustrated in Figure~\ref{fig:framework}, and the roles of its core components are summarized in Table~\ref{tab:components}. Each investigation begins from a target reaction specification. Modular Scientific Skills provide standardized operations and physicochemical checks for structure generation, transition-state search, frequency and IRC analysis, electronic-structure diagnostics, and thermochemical evaluation. The Model Context aggregates the research goal, completed calculations, and active hypotheses, enabling the LLM to plan the next computational step and update its mechanistic assessment upon receiving each result. The Task Controller coordinates sequential and branching task execution and handles exceptions, while Managed Computation runs quantum chemical jobs on local or remote compute resources.

Within CoRAgent, every quantum chemical calculation directly drives subsequent exploration decisions (Algorithm~1). Candidate structures are promoted to validated mechanistic results in Research Memory only after passing molecular-identity, geometric, numerical-convergence, stationary-point, and path-connectivity checks. Outputs that fail any check---such as an imaginary mode unrelated to the target bond change, an aborted IRC trajectory, or an unstable wavefunction---are retained as diagnostic records to guide geometry reconstruction, integrator substitution, or elimination of untenable hypotheses.

Research Memory stores the evolving research state as structured records linking molecular and reaction definitions, mechanistic hypotheses, executed calculations and their artifacts (input geometries, optimized coordinates, raw logs, and parsed metrics), and validation statuses. Through this persistent memory, the agent tracks which reaction coordinates have already been probed, distinguishes numerical convergence failures from chemically negative findings, and avoids redundant calculations.

\begin{table}[htbp]
  \centering
  \caption{Core Components of the CoRAgent Framework and Their Roles in Mechanistic Investigation}
  \label{tab:components}
  \small
  \begin{tabularx}{\textwidth}{>{\raggedright\arraybackslash}p{3.6cm} >{\raggedright\arraybackslash}X >{\raggedright\arraybackslash}X}
    \toprule
    Component & Function & Contribution to Research Workflow \\
    \midrule
    Model Context & Aggregates research goals, task state, history, and current evidence & Supplies decision context for hypothesis selection and result interpretation \\
    Research Memory & Maintains linked records of structures, hypotheses, jobs, and validation states & Ensures consistency of chemical identity, validation status, and provenance \\
    Scientific Skills & Encapsulates quantum chemical operations, standardized I/O, and physicochemical checks & Translates mechanistic hypotheses into executable calculations and verification checks \\
    Managed Computation & Executes and monitors local or remote quantum chemical jobs & Produces raw computational outputs under explicit theoretical settings \\
    Artifact Store & Archives inputs, geometries, outputs, parsed tables, and figures & Enables artifact retrieval and end-to-end provenance traceability \\
    Task Controller & Coordinates sequential runs, branching exploration, and result synthesis & Orchestrates candidate comparison, strategy adaptation, and mechanistic reporting \\
    \bottomrule
  \end{tabularx}
\end{table}

\begin{table}[htbp]
  \centering
  \caption*{\textbf{Algorithm 1.} Evidence-Driven Reaction Mechanism Research Loop}
  \small
  \begin{tabularx}{\textwidth}{r X}
    \toprule
    \multicolumn{2}{@{}p{\textwidth}@{}}{\textbf{Input:} Research question $Q$; molecular and reaction definition $D$ (atom mapping, charge, multiplicity); computational protocol $P$ (level of theory, budget)} \\
    \multicolumn{2}{@{}p{\textwidth}@{}}{\textbf{Output:} Validated stationary points, reaction pathways, and energy-profile report $\mathcal{R}$} \\
    \midrule
    1: & $\mathcal{M} \leftarrow \text{Initialize Research Memory from } Q, D, P$ \\
    2: & \textbf{while} $\mathcal{M}$ contains untested hypotheses or incomplete verifications \textbf{and} budget remains \textbf{do} \\
    3: & \quad $h \leftarrow \text{Propose next mechanistic hypothesis given current evidence in } \mathcal{M}$ \\
    4: & \quad $s \leftarrow \text{Select Scientific Skill corresponding to } h$ \\
    5: & \quad $j \leftarrow \text{Construct input for } s \text{ and run molecular/geometric preflight checks}$ \\
    6: & \quad \textbf{if} preflight check fails \textbf{then} \\
    7: & \quad\quad Record failure reason in $\mathcal{M}$; revise $h$ or input; \textbf{continue} \\
    8: & \quad \textbf{end if} \\
    9: & \quad $o \leftarrow \text{Execute } j \text{ via Managed Computation}$ \\
    10: & \quad $v \leftarrow \text{Evaluate } o \text{ against mapping, stationary-point/connectivity, and electronic-state criteria}$ \\
    11: & \quad \textbf{if} all required checks in $v$ are satisfied \textbf{then} \\
    12: & \quad\quad Record $o$ in $\mathcal{M}$ as a validated mechanistic result \\
    13: & \quad \textbf{else} \\
    14: & \quad\quad Record $o$ in $\mathcal{M}$ as a diagnostic record and determine the next action from $v$ \\
    15: & \quad \textbf{end if} \\
    16: & \quad If supplementary verification is requested, append it to $\mathcal{M}$ as an active hypothesis \\
    17: & \textbf{end while} \\
    18: & $\mathcal{R} \leftarrow \text{Synthesize validated stationary points, pathways, and energetics from } \mathcal{M}$ \\
    19: & \textbf{return} $\mathcal{R}$ \\
    \bottomrule
  \end{tabularx}
\end{table}

\subsection{Research-State Representation and Validation Criteria}

The reliability of records written to Research Memory is enforced by physicochemical validation checks embedded within Scientific Skills, covering three core stages: (1) preflight verification of elemental composition, net charge, spin multiplicity, and atom mapping; (2) verification of stationary-point character (zero imaginary frequencies for minima, exactly one imaginary frequency corresponding to the target bond formation or cleavage for transition states) and reaction-path connectivity via full IRC, local quadratic approximation (LQA) integration,\cite{page1988} or bidirectional displacement optimizations along the imaginary mode with endpoint confirmation; and (3) consistency of thermochemical reference baselines within each energy profile together with wavefunction stability and spin-expectation ($\sval$, before spin annihilation) diagnostics for open-shell systems. Only stationary points passing the required checks are used to construct reaction pathways and mechanistic conclusions; full validation records for all three cases are summarized in Table~S2 of the Supporting Information.

\subsection{Scientific Skills}

CoRAgent encapsulates core quantum chemical operations for reaction-mechanism research as a suite of modular Scientific Skills (Table~\ref{tab:skills}), spanning molecular definition, conformational and reaction-path sampling, electronic-structure execution, physicochemical verification, and thermochemical analysis. Guided by the active mechanistic hypotheses in Research Memory, the LLM invokes the appropriate skills on demand and translates their structured numerical and diagnostic feedback into subsequent exploratory decisions.

\begin{table}[htbp]
  \centering
  \caption{Scientific Skills Used in the CoRAgent Workflow}
  \label{tab:skills}
  \small
  \begin{tabularx}{\textwidth}{>{\raggedright\arraybackslash}p{3.4cm} >{\raggedright\arraybackslash}p{5.2cm} >{\raggedright\arraybackslash}X}
    \toprule
    Skill Group & Skill Modules & Role in This Study \\
    \midrule
    Structure definition & \texttt{material-preparation}; \texttt{structure-assessment} & Parses SMILES or XYZ inputs; fixes atom identities, reaction mapping, and spin states. \\
    Geometry \& candidates & \texttt{geometry-preflight}; \texttt{reactive-geometry}; \texttt{candidate-generation} & Screens steric clashes and geometric validity; builds reactive complexes and TS guesses. \\
    Sampling \& backends & \texttt{crest}; \texttt{xtb}; \texttt{method-selection} & Samples conformers and complexes; performs low-cost screening and selects theory levels. \\
    Electronic structure \& validation & \texttt{gaussian}; \texttt{validation}; \texttt{surface-crossing} & Runs optimizations, frequencies, IRC trajectories, and spin-surface diagnostics. \\
    Energetics \& reporting & \texttt{energetics}; \texttt{chemical-report} & Compiles thermochemistry, energy profiles, figures, and provenance-linked reports. \\
    \bottomrule
  \end{tabularx}
\end{table}

\subsection{Computational Details and Model Evaluation}

All density functional theory (DFT) geometry optimizations, harmonic frequency calculations, IRC path integrations, and single-point energy evaluations were performed with Gaussian~16 (Revision A.03)\cite{gaussian16} in the gas phase at the M06-2X/6-31G(d,p) level.\cite{zhao2008,hariharan1973} Low-cost conformational screening and preliminary PES exploration employed GFN2-xTB\cite{bannwarth2019} and CREST.\cite{pracht2020} Thermal free-energy corrections were computed at 298.15~K and 1~atm under the rigid-rotor harmonic-oscillator (RRHO) approximation. Unrestricted UM06-2X was used for open-shell and broken-symmetry singlet\cite{noodleman1981} calculations, whereas restricted M06-2X was used for closed-shell species. Atomic charge distributions were evaluated via natural population analysis (NPA)\cite{reed1985} and Mulliken population analysis. To maintain a uniform baseline across all reaction systems, all main-text energy profiles report relative electronic energies ($\Delta E$, in $\kcal$) referenced to separated reactants ($r_1 + r_2$) at the same level of theory; corresponding absolute energies and 298.15~K, 1~atm Gibbs free energies ($\Delta G$) are compiled in Tables~S3--S7 of the Supporting Information, and full software versions and representative keywords are detailed in Section~S3 and Table~S1.

Each reaction system was independently investigated under identical initial prompts and computational settings by two distinct LLM models (Table~\ref{tab:models}), using separate model contexts and workspaces. For each case, results from GPT-6 Astra serve as the primary analysis, while the second LLM run serves as an independent cross-model replicate to assess the sensitivity of mechanistic conclusions to the planning model. For DA002, to benchmark against the literature values of Chopin et al.\cite{chopin2009} and quantify functional and dispersion effects, the M06-2X stationary points were further re-optimized with frequency calculations at the B3LYP/6-31G(d,p)\cite{becke1993,lee1988} and B3LYP-D3/6-31G(d,p)\cite{grimme2010} levels, supplemented by B3LYP//M06-2X single-point calculations (Table~S5). Key diagnostic findings and adaptive computational decisions made during the investigations are summarized in Table~\ref{tab:decisions}.

\begin{table}[htbp]
  \centering
  \caption{LLM Models and Analytical Roles for Each Benchmark Case}
  \label{tab:models}
  \small
  \begin{tabularx}{\textwidth}{>{\raggedright\arraybackslash}p{1.8cm} >{\raggedright\arraybackslash}p{3.2cm} >{\raggedright\arraybackslash}p{3.4cm} >{\raggedright\arraybackslash}X}
    \toprule
    Case & Primary Model & Cross-Model Replicate & Comparison Focus \\
    \midrule
    DA001 & GPT-6 Astra & DeepSeek v4 Pro & \textit{endo}/\textit{exo} topology and relative energies \\
    DA002 & GPT-6 Astra & GPT-5.6 sol & Stepwise pathway and functional dependence \\
    H001 & GPT-6 Astra & GPT-5.6 sol & HAT, spin states, and ROOH competition \\
    \bottomrule
  \end{tabularx}
\end{table}

\subsection{Molecular Definitions, Atom Mapping, and Initial Geometries}

The three benchmark cases span distinct molecular input formats. DA001 is specified by reactant and product SMILES strings, from which molecular graphs, explicit atom identities, atom mappings, and mapped 3D starting geometries are generated; conformer screening and transition-state searches operate on XYZ coordinates, which are converted into Gaussian inputs. DA002 provides XYZ coordinates directly for the BF$_3$--aldehyde adduct, the diene, and the target cycloadduct; CoRAgent preserves original atom ordering, establishes a full-atom mapping, and builds initial guesses for TS, intermediate, and product structures accordingly. H001 is specified by a radical-annotated reaction SMILES string; reactant components are initialized separately before assembling initial geometries for triplet HAT and nominal-singlet C--O coupling. Initial prompts are provided in Section~S1, source coordinates and atom-mapping definitions in Section~S2, and computational specifications in Section~S3 of the Supporting Information.

\section{Results}

\subsection{1,3-Butadiene--Propene Diels--Alder Cycloaddition (DA001)}

The first benchmark examines the Diels--Alder cycloaddition of 1,3-butadiene and propene yielding 4-methylcyclohexene. Starting from SMILES, GPT-6 Astra established the reaction mapping, generated the reactive \textit{gauche} (\textit{s-cis}-like) conformer from the global \textit{s-trans} minimum of 1,3-butadiene, and constructed both \textit{endo} and \textit{exo} approach orientations. Using constrained optimizations along the two forming C$\cdots$C distances as initial guesses, saddle-point optimization located both \textit{endo} and \textit{exo} first-order transition states ($514.2i$ and $518.1i~\cm$). The forming C--C distances are nearly equal ($2.24/2.28~\ang$ for \textit{endo} and $2.22/2.30~\ang$ for \textit{exo}), characterizing nearly synchronous concerted cycloadditions. Because the PES on the reactant side is exceptionally flat, standard IRC integration failed to converge; CoRAgent therefore switched to LQA integration and performed unconstrained endpoint optimizations, confirming that both saddle points connect their respective reactant complexes to 4-methylcyclohexene (Figure~S1a). To test a competing stepwise diradical pathway, GPT-6 Astra verified restricted wavefunction stability at both transition states (no RHF$\to$UHF instability) and performed asymmetric constrained scans along single C--C bond formation, which relaxed directly to the closed-shell cycloadduct upon constraint release; independently, DeepSeek v4 Pro optimized broken-symmetry diradical guesses that collapsed to the closed-shell product ($\sval = 0$). Neither model located an open-shell intermediate. DeepSeek v4 Pro independently recovered the same two saddle points ($513.4i$ and $519.0i~\cm$) and verified identical connectivity via IRC endpoint optimization (Tables~S2 and S4).

\begin{figure}[htbp]
  \centering
  \includegraphics[width=\textwidth]{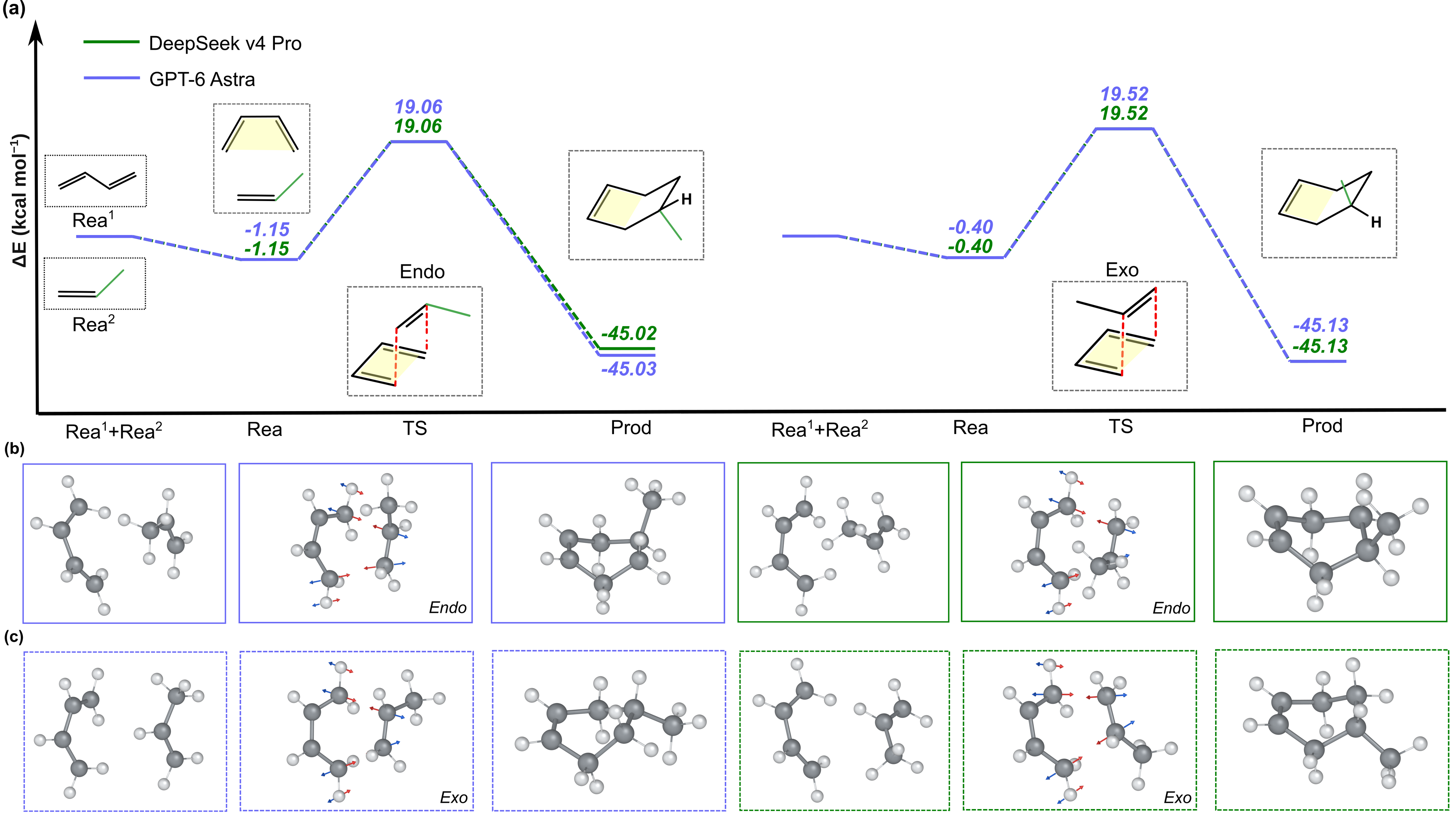}
  \caption{The \textit{endo} and \textit{exo} pathways of the 1,3-butadiene--propene Diels--Alder reaction (DA001). (a) Relative electronic energy ($\Delta E$) profiles at the M06-2X/6-31G(d,p) level referenced to separated \textit{s-trans}-1,3-butadiene and propene ($\text{Rea}^1 + \text{Rea}^2$); \textit{endo} pathway on the left ($\text{Rea}: -1.15$, $\text{TS}: 19.06$, $\text{Prod}: -45.03/-45.02~\kcal$) and \textit{exo} pathway on the right ($\text{Rea}: -0.40$, $\text{TS}: 19.52$, $\text{Prod}: -45.13~\kcal$). (b) \textit{endo} and (c) \textit{exo} 3D structures of reactant complexes, transition states (arrows denote imaginary vibrational modes), and IRC-endpoint products. Blue denotes GPT-6 Astra and green denotes DeepSeek v4 Pro. Corresponding 298.15~K Gibbs free energies and lowest-energy product conformers are listed in Tables~S3 and S4.}
  \label{fig:da001}
\end{figure}

Both independent runs yield identical reactant--transition-state--product topologies. Referenced to separated \textit{s-trans}-1,3-butadiene and propene ($r_1 + r_2$), electronic energy differences between the two models across reactant complexes, transition states, and IRC-endpoint products are all within $0.01~\kcal$ (Figure~\ref{fig:da001}a, Table~S4). Along this unified baseline, the \textit{endo} pathway proceeds from a reactant complex at $-1.15~\kcal$ through a transition state at $19.06~\kcal$ to an IRC-endpoint product at $-45.03~\kcal$ (DeepSeek v4 Pro: $-45.02~\kcal$); the \textit{exo} pathway proceeds from a reactant complex at $-0.40~\kcal$ through a transition state at $19.52~\kcal$ to an IRC-endpoint product at $-45.13~\kcal$. Thus, the \textit{endo} transition state lies $0.46~\kcal$ below the \textit{exo} transition state. Including 298.15~K, 1~atm thermal free-energy corrections preserves the same selectivity trend, yielding activation free energies of $33.9$ (\textit{endo}) and $34.3~\kcal$ (\textit{exo}) ($\Delta\Delta G^\ddagger = 0.4~\kcal$, corresponding to an $\sim$2:1 \textit{endo}/\textit{exo} approach preference at 298.15~K; Table~S4). Because only a single stereocenter is formed in an achiral environment, the two enantiomers are isoenergetic and this difference reflects facial approach orientation rather than enantioselectivity.

Conformational effects on both reactant and product sides are clearly resolved. The \textit{s-trans} conformer of 1,3-butadiene is the global minimum, and the reactive \textit{gauche} (\textit{s-cis}-like) conformer lies $2.74~\kcal$ higher in electronic energy (identical across both models; $2.65~\kcal$ in free energy, Table~S4), a preorganization penalty already embedded in the separated-reactant barriers above. On the product side, the 4-methylcyclohexene conformers directly connected to the IRC endpoints lie at $-45.03$ (\textit{endo}) and $-45.13~\kcal$ (\textit{exo}), whereas subsequent conformational searching locates a lower-energy product conformer at $-51.21~\kcal$ (DeepSeek v4 Pro independently locates a distinct local conformer at $-50.59~\kcal$; corresponding $\Delta G_{\text{rxn}} = -32.11$ and $-31.16~\kcal$, Table~S4). Accordingly, Figure~\ref{fig:da001} displays the path-connected IRC-endpoint conformers, while overall reaction thermodynamics are evaluated using the lowest-energy product conformer.

\subsection{\texorpdfstring{BF$_3$}{BF3}-Coordinated Benzofuran Carbaldehyde--Dimethoxybutadiene Cycloaddition (DA002)}

The second benchmark investigates the cycloaddition of BF$_3$-coordinated benzofuran-3-carbaldehyde with 1,3-dimethoxybutadiene, probing intermediate identification and functional dependence. Taking three XYZ files as input, GPT-6 Astra preserved atom ordering, established the full-atom mapping, and performed a 2D constrained PES scan along the two forming C$\cdots$C bonds (C8$\cdots$C22 and C9$\cdots$C25) using GFN2-xTB (Figure~S2b), complemented by CREST/GFN2-xTB monomer and complex screening. Here C8 and C9 correspond to C2 and C3 of the benzofuran ring (with the formyl group C10=O11 attached to C9), and C22 and C25 correspond to the unsubstituted and methoxy-bearing terminal carbons of the diene (atom numbering detailed in Section~S2). The 2D PES scan reveals a markedly lower-energy valley corresponding to initial C8--C22 bond formation. Subsequent M06-2X optimizations located the first bond-forming transition state TS1 ($403.8i~\cm$, $\text{C8}\cdots\text{C22} = 2.05~\ang$), intermediate INT ($\text{C8--C22} = 1.61~\ang$, $\text{C9}\cdots\text{C25} = 2.71~\ang$), and ring-closure transition state TS2 ($126.8i~\cm$, $\text{C9}\cdots\text{C25} = 2.23~\ang$). Because multiple starting orientations converged to the same intermediate basin, orientation energetics and facial selectivity were evaluated separately. Independent execution by GPT-5.6 sol reproduced the identical TS1--INT--TS2 sequence with electronic energy differences below $0.1~\kcal$ at every stationary point (Table~S5). GPT-5.6 sol also re-located TS1 via QST2 and performed a 2D constrained M06-2X PES scan along both forming bond distances (Figure~S2a), confirming the C8--C22-first valley while placing C9--C25-first geometries $\sim$20~$\kcal$ higher in energy.

\begin{figure}[htbp]
  \centering
  \includegraphics[width=\textwidth]{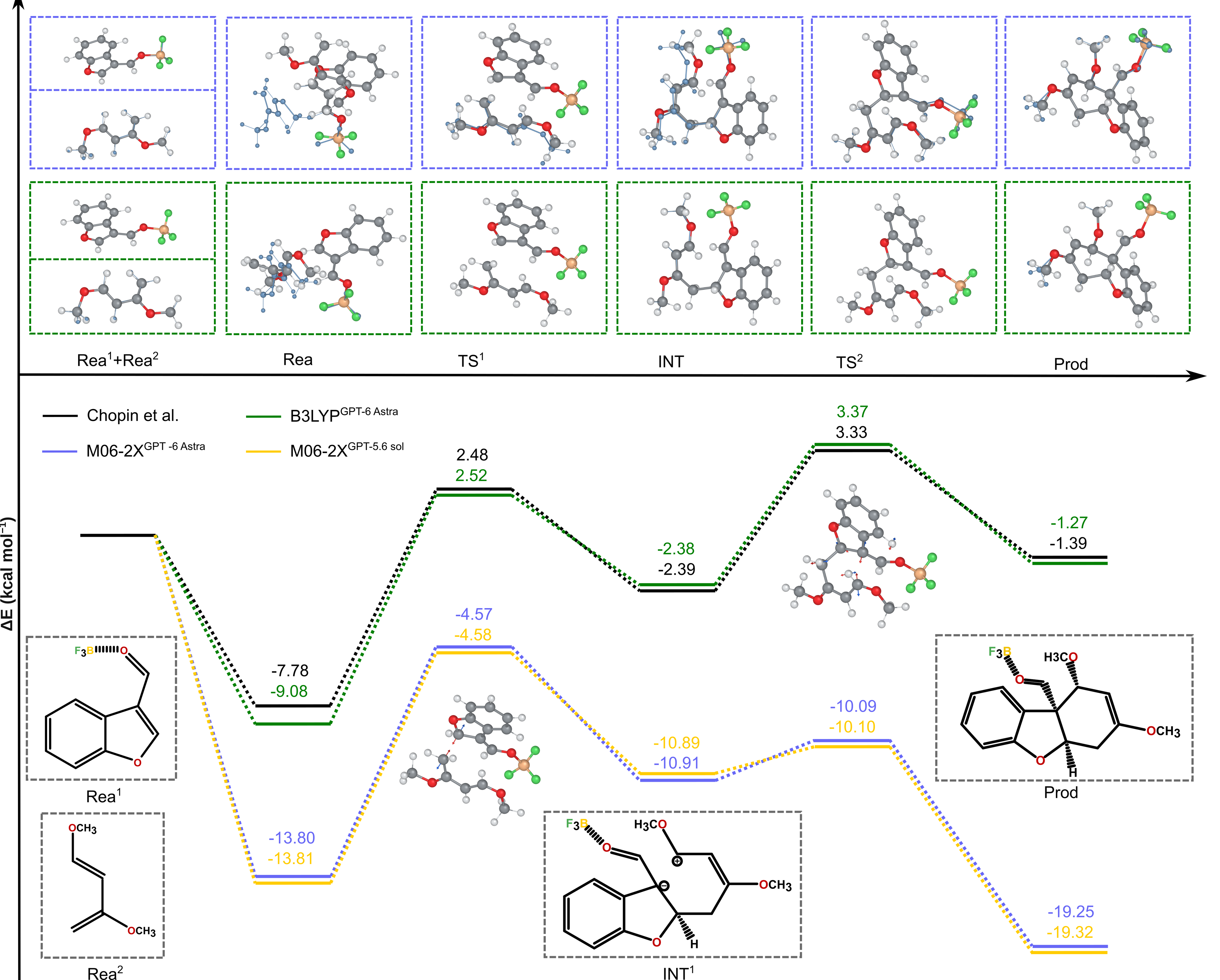}
  \caption{Structures and electronic energy profiles for the stepwise cycloaddition of BF$_3$-coordinated benzofuran-3-carbaldehyde and 1,3-dimethoxybutadiene (DA002). Top panels show M06-2X (blue boxes) and B3LYP (green boxes) structures from GPT-6 Astra for separated reactants ($\text{Rea}^1 + \text{Rea}^2$, denoted $r_1 + r_2$ in the text), reactant complex ($\text{Rea}$, $r$), $\text{TS}^1$ (TS1), INT, $\text{TS}^2$ (TS2), and product ($\text{Prod}$, $p$). The bottom panel compares M06-2X (GPT-6 Astra and GPT-5.6 sol), B3LYP/6-31G(d,p) re-optimizations from the M06-2X structures, and the reference values of Chopin et al.\cite{chopin2009} All curves are referenced to their respective separated reactants; dashed connectors indicate stationary-point ordering only. The resonance structure and electronic analysis of INT are shown in Figure~S4; connectivity diagnostics are presented in Figure~S1b and Table~S2.}
  \label{fig:da002}
\end{figure}

Along the M06-2X electronic energy profile referenced to separated reactants $r_1 + r_2$, the reactant complex $r$, TS1, INT, TS2, and product $p$ lie at $-13.80$, $-4.57$, $-10.91$, $-10.09$, and $-19.25~\kcal$, respectively (Table~S3). The local barrier for initial C--C bond formation ($\text{TS1} - r$) is $9.2~\kcal$, whereas ring closure ($\text{TS2} - \text{INT}$) faces an electronic barrier of only $0.8~\kcal$. Including zero-point and thermal free-energy corrections (298.15~K, 1~atm), TS2 remains $1.5~\kcal$ above INT (GPT-5.6 sol: $1.9~\kcal$), confirming that INT persists as a local minimum on the free-energy surface; TS1 remains the highest-free-energy stationary point ($11.9~\kcal$), with an overall reaction free energy of $-2.3~\kcal$ (Table~S5). A 1D M06-2X relaxed scan from INT along the forming C9$\cdots$C25 bond exhibits a shallow maximum of only $+0.75~\kcal$ near $2.29~\ang$ (Figure~S1b), fully consistent with the low TS2 barrier and small imaginary frequency ($126.8i~\cm$). The two M06-2X runs nearly coincide, with inter-model deviations far smaller than inter-functional differences.

In path-connectivity verification, the flat PES around TS1 prevented standard IRC integration from converging to the endpoints; connectivity was therefore verified via bidirectional displacement optimizations along the imaginary mode (Table~\ref{tab:decisions}), relaxing cleanly to reactant complex $r$ and intermediate INT. For TS2, bidirectional IRC integration reached minima within one step in each direction, and subsequent optimizations yielded INT and product $p$. Together, these stationary-point and connectivity verifications firmly establish the ``first bond formation--intermediate--ring closure'' stepwise mechanism (Table~S2).

Functional and dispersion effects were further evaluated at the B3LYP/6-31G(d,p) and B3LYP-D3/6-31G(d,p) levels. B3LYP re-optimizations agree with the reference values of Chopin et al.\cite{chopin2009} within $1.3~\kcal$ across all five states ($r$, TS1, INT, TS2, $p$), and the separated-reactant total energies agree within $0.01~\kcal$, confirming equivalence of the theoretical level. Relative to M06-2X, B3LYP predicts higher local barriers ($\text{TS1} - r = 11.6$, $\text{TS2} - \text{INT} = 5.7~\kcal$) and substantially weaker complex and product stabilization. Adding Grimme's D3 dispersion correction restores M06-2X-like stabilization of $r$ ($-16.3~\kcal$) and INT ($-14.5~\kcal$), yet the ring-closure barrier ($\text{TS2} - \text{INT}$) remains $5.5~\kcal$ (Table~S5). Thus, complex stabilization differences arise primarily from dispersion, whereas the second-step barrier is governed by the underlying density functional. Crucially, both on the electronic energy surface (M06-2X: $\text{TS1}~{-4.57} > \text{TS2}~{-10.09}$; B3LYP: $\text{TS1}~2.52 < \text{TS2}~3.37$; B3LYP-D3: $\text{TS1}~{-9.20} < \text{TS2}~{-9.01}~\kcal$) and on the 298.15~K Gibbs free-energy surface (Table~S5), B3LYP and B3LYP-D3 place TS2 above TS1, shifting the rate-determining transition state from initial bond formation (TS1) to ring closure (TS2). In summary, all three functionals consistently support a stepwise cycloaddition mechanism for DA002, whereas assignment of the rate-determining step is functional-dependent and warrants higher-level electronic-structure refinement.

Whether INT is a diradical or a closed-shell zwitterion determines the electronic nature of the initial bond-forming step. At the INT geometry, GPT-6 Astra confirmed that the restricted M06-2X wavefunction is stable, broken-symmetry initial guesses converge back to the identical closed-shell solution ($\sval = 0$), and the vertical triplet state lies $45.0~\kcal$ above the singlet (Table~S2), decisively ruling out diradical character. NPA assigns $+0.65~e$ to the diene fragment and $-0.65~e$ to the BF$_3$--aldehyde fragment (Figure~S4a). Along $r \to \text{TS1} \to \text{INT} \to \text{TS2} \to p$, the Mulliken charge of the diene fragment rises from near zero to $+0.58~e$ at INT before falling to $+0.16~e$ in $p$, while the molecular dipole moment peaks from $7.9$~D to $12.4$~D and returns to $8.0$~D (Figure~S4b,c). Geometric changes at INT reinforce this assignment: the formyl C10--O11 bond lengthens from $1.24$ to $1.29~\ang$, C9--C10 contracts from $1.43$ to $1.37~\ang$, and B--O11 shortens from $1.64$ to $1.54~\ang$, consistent with a BF$_3$-coordinated enolate anion; on the diene moiety, C25--O26 and C23--O28 shorten to $1.29$ and $1.33~\ang$, characteristic of a dimethoxy-stabilized allyl cation (Figure~S4d). All changes reverse upon ring closure past TS2. INT is therefore a closed-shell zwitterion, represented by the BF$_3$-enolate/allyl-cation resonance structure in Figure~S4a.

\subsection{HAT and Competitive Coupling of a \texorpdfstring{$\beta$}{beta}-Keto Carbon Radical with \texorpdfstring{$\HOtwo$}{HO2} (H001)}

The third benchmark (H001) investigates spin-surface competition between triplet hydrogen-atom transfer and singlet C--O radical coupling for the $\beta$-keto carbon radical 2,4-dimethyl-3-oxopentan-1-yl radical ($(\text{CH}_3)_2\text{CHC(=O)CH(CH}_3)\text{CH}_2\bullet$, denoted $\Rrad$) reacting with $\HOtwo$, forming 2,4-dimethyl-3-pentanone (RH) plus $\tOtwo$ via HAT or the hydroperoxide ROOH via C--O coupling. Starting from the radical-annotated reaction SMILES, GPT-6 Astra defined each component and spin state, performed conformer screening to obtain representative geometries of $\Rrad$, RH, and ROOH, and explored both the triplet and nominal-singlet PESs. On the triplet surface, the HAT transition state ($797.9i~\cm$, $\text{C}\cdots\text{H} = 1.58~\ang$, $\text{O--H} = 1.07~\ang$) connects cleanly via bidirectional IRC to the $\Rrad\cdots\text{HO}_2$ prereaction complex and the $\text{RH}\cdots\tOtwo$ product complex (Figure~S1c), both confirmed as zero-imaginary-frequency minima upon re-optimization; a triplet relaxed scan along the C$\cdots$H coordinate yields a fully consistent profile (Figure~S3a). On the nominal-singlet surface, GPT-6 Astra located a broken-symmetry saddle point ($1400.9i~\cm$, $\sval = 1.01$) whose imaginary mode corresponds to H transfer rather than C--O bond formation and thus cannot serve as a coupling transition state; all other singlet TS searches either relaxed to ROOH minima or converged to modes unrelated to C--O coupling. Independent execution by GPT-5.6 sol located the identical triplet HAT transition state ($805.5i~\cm$, electronic energy difference $< 0.001~\kcal$ relative to GPT-6 Astra), and its singlet C--O coupling search likewise yielded no saddle point satisfying the target imaginary-mode and connectivity criteria.

\begin{figure}[htbp]
  \centering
  \includegraphics[width=\textwidth]{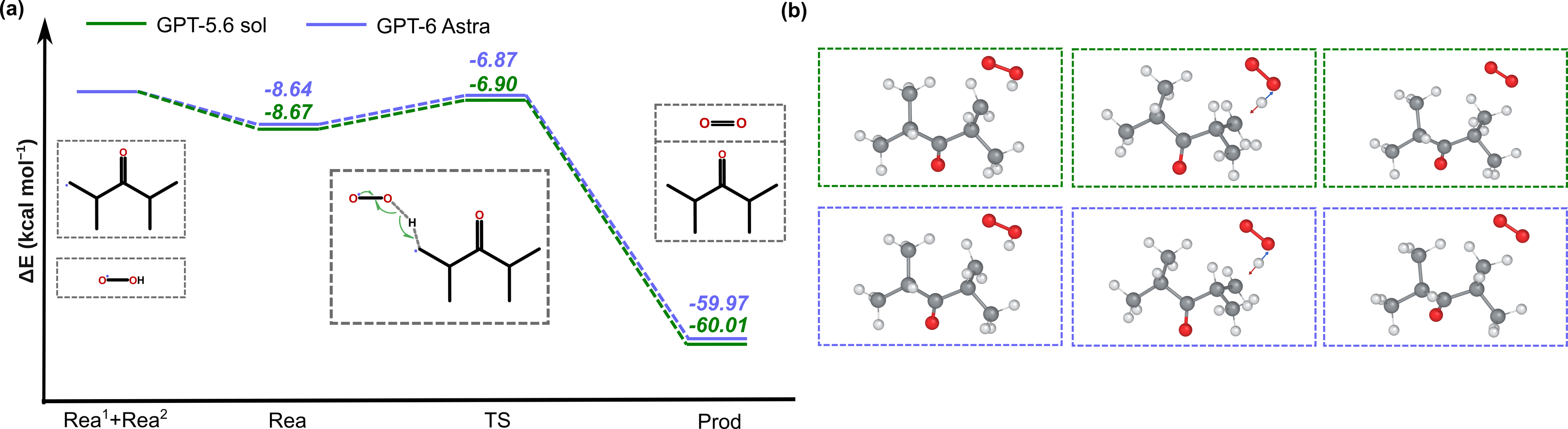}
  \caption{Triplet HAT electronic energy profile and stationary-point structures for the reaction of the $\beta$-keto carbon radical ($\Rrad$) with $\HOtwo$ (H001). (a) Relative electronic energy ($\Delta E$) profile at the UM06-2X/6-31G(d,p) level referenced to separated reactants $\Rrad + \HOtwo$ ($\text{Rea}^1 + \text{Rea}^2$); prereaction complex ($\text{Rea}$), transition state (TS), and product complex ($\text{Prod}$, $\text{RH}\cdots\tOtwo$) lie at $-8.64$ ($-8.67$), $-6.87$ ($-6.90$), and $-59.97$ ($-60.01$)~$\kcal$, respectively (GPT-5.6 sol values in parentheses), corresponding to a local barrier of $1.76~\kcal$ from the prereaction complex. (b) 3D structures of prereaction complex, TS (arrows indicate the imaginary mode), and product complex. Blue denotes GPT-6 Astra and green denotes GPT-5.6 sol. Singlet ROOH energetics and 298.15~K Gibbs free energies are provided in Tables~S3 and S7.}
  \label{fig:h001}
\end{figure}

Along the unified electronic energy profile referenced to separated $\Rrad + \HOtwo$ (Figure~\ref{fig:h001}a, Tables~S3 and S7), the prereaction complex $\Rrad\cdots\text{HO}_2$ is stabilized at $-8.64~\kcal$ (GPT-5.6 sol: $-8.67~\kcal$), placing the HAT transition state below the separated-reactant asymptote at $-6.87~\kcal$ (GPT-5.6 sol: $-6.90~\kcal$), characteristic of a submerged barrier; the local electronic barrier from the complex is $1.76~\kcal$ in both models. Past the transition state, the energy drops sharply to $-59.97~\kcal$ for the $\text{RH}\cdots\tOtwo$ complex (GPT-5.6 sol: $-60.01~\kcal$) and $-57.74~\kcal$ for separated $\text{RH} + \tOtwo$ (GPT-5.6 sol: $-57.59~\kcal$). Inter-model differences across all three stationary points along the primary pathway are only $0.03$--$0.04~\kcal$. Including 298.15~K, 1~atm zero-point and entropic corrections (Table~S7), bimolecular association entropy raises the prereaction complex and HAT transition state to $3.49$ and $3.56~\kcal$ in free energy (apparent $\Delta G^\ddagger = 3.56~\kcal$, or $\sim$1.7~$\kcal$ under a 1~M standard state; intra-complex $\Delta G^\ddagger = 0.07~\kcal$; $\Delta G_{\text{rxn}} = -53.56~\kcal$), underscoring that quantitative rate-constant estimation requires explicit treatment of bimolecular complexation.

On the singlet surface, the C--O coupling adduct ROOH is a closed-shell minimum; unrestricted broken-symmetry optimization likewise converges to the closed-shell solution ($\sval = 0$). Across five sampled conformers, the lowest-energy ROOH conformer lies at $\Delta E = -80.30~\kcal$ (range $-78.72$ to $-80.30~\kcal$; corresponding $\Delta G = -61.24$ to $-60.03~\kcal$, Table~S7), $22.6~\kcal$ lower in electronic energy ($7.7~\kcal$ lower in free energy) than the separated HAT products, establishing ROOH as the thermodynamically favored product. Because kinetic branching depends on the singlet coupling barrier and no singlet saddle point satisfied the joint imaginary-mode, connectivity, and spin criteria, CoRAgent refrains from reporting a HAT/ROOH kinetic branching ratio. Along the C$\cdots$O coordinate, broken-symmetry calculations exhibit discontinuous $\sval$ jumps between $0$ and $0.92$ across adjacent geometries (Figure~S3b,c), indicating branch switching between distinct electronic solutions that must be analyzed separately.

\section{Discussion}

Across all three benchmark cases, computational diagnostics directly reshaped the downstream search trajectory (Table~\ref{tab:decisions}) in three recurring ways. First, in response to saddle-point and path-integration anomalies, QST3 drift toward the product basin (DA001, DeepSeek v4 Pro) or QST2 convergence to an unintended saddle point ($161i~\cm$, DA002) prompted the agent to construct transition-state guesses via constrained scans; similarly, premature IRC termination on flat potential regions triggered LQA integration with endpoint optimization in DA001 and bidirectional imaginary-mode displacement optimizations for DA002 TS1. Second, in competitive-mechanism discrimination, wavefunction stability checks, asymmetric constrained scans, and broken-symmetry optimizations jointly ruled out a stepwise diradical pathway in DA001, while stability analysis, vertical singlet--triplet gaps, and NPA charges eliminated diradical character for DA002 INT. Third, in multi-spin-state competition (H001), diagnosing that a singlet broken-symmetry saddle point corresponded to H transfer rather than C--O coupling and detecting discontinuous $\sval$ switching along the C$\cdots$O scan prevented erroneous kinetic branching claims, restricting ROOH to a thermodynamic competitor while partitioning the coupling scan by electronic solution.

\begin{table}[htbp]
  \centering
  \caption{Key Diagnostic Findings and Adaptive Computational Decisions Across the Three Benchmark Cases}
  \label{tab:decisions}
  \small
  \begin{tabularx}{\textwidth}{>{\raggedright\arraybackslash}p{1.4cm} >{\raggedright\arraybackslash}X >{\raggedright\arraybackslash}X}
    \toprule
    Case & Key Diagnostic Finding & Adaptive Computational Decision \\
    \midrule
    DA001 & Standard IRC failed to converge on the flat reactant-side PES & Switched to LQA integration and performed unconstrained optimization of truncated endpoints \\
    DA001 & Closed-shell wavefunctions of both TSs are stable & Probed stepwise diradical route via asymmetric constrained scans; geometries relaxed to product upon release \\
    DA001 & QST3 drifted into the product region (DeepSeek v4 Pro) & Generated \textit{endo}/\textit{exo} TS guesses via 2D GFN2-xTB PES scans \\
    DA002 & QST2 converged to an unintended product-like saddle point ($161i~\cm$) & Generated TS guesses via constrained scans along forming bond coordinates \\
    DA002 & Both GFN2-xTB and M06-2X 2D constrained PES scans revealed a C8--C22-first low-energy valley & Sequentially localized TS1, INT, and TS2 along the stepwise pathway \\
    DA002 & Flat PES near TS1 prevented standard IRC convergence & Verified connectivity via bidirectional displacement optimizations along the imaginary mode \\
    DA002 & Need to distinguish diradical vs. zwitterionic character of INT & Conducted wavefunction stability, vertical triplet energy, and NPA charge analyses (Figure~S4) \\
    H001 & Singlet broken-symmetry saddle point exhibited an H-transfer mode ($1400.9i~\cm$) & Rejected as a coupling TS; reported ROOH solely as a thermodynamic competitor \\
    H001 & Discontinuous $\sval$ jumps occurred between adjacent geometries in BS scans & Partitioned and analyzed the C$\cdots$O energy profile by distinct electronic solutions \\
    H001 & Further verification of singlet C--O coupling TS needed in GPT-5.6 sol run & Conducted supplementary singlet coupling TS searches; no valid saddle point met mode and connectivity criteria \\
    \bottomrule
  \end{tabularx}
\end{table}

These behaviors distinguish CoRAgent from conventional workflow managers and provenance frameworks. Provenance logs record which input produced a given number, yet cannot judge whether a converged stationary point represents the intended elementary step; fixed workflows execute predefined pipelines reliably, yet cannot revise chemical hypotheses when confronted with mismatched imaginary modes, aborted IRCs, or $\sval$ discontinuities. Within CoRAgent, normal job termination and mechanistic validation are explicitly decoupled, and failed checks function as actionable diagnostics driving subsequent exploration.

Cross-model and cross-functional comparisons expose two distinct layers of uncertainty. At a fixed M06-2X/6-31G(d,p) level, two independent LLM models recover identical stationary-point topologies across all three systems, with relative electronic energy differences below $0.1~\kcal$ along the primary pathways (DA001 $\le 0.01$, DA002 $\le 0.07$, H001 $\le 0.04~\kcal$; corresponding free-energy differences $\le 0.3~\kcal$), indicating that mechanistic conclusions are insensitive to the choice of planning LLM. By contrast, functional choice exerts a much larger impact: in DA002, dispersion primarily shifts complex and intermediate stabilization while the functional itself governs the ring-closure barrier, together dictating whether TS1 or TS2 is higher in energy. For stepwise reactions with shallow-well zwitterionic intermediates, a single functional reliably establishes the stepwise topology, whereas definitive rate-determining-step assignment requires higher-level theory.

Current limitations of CoRAgent stem from skill coverage, validation scope, and evaluation scale. The agent can invoke only encapsulated structure-generation, electronic-structure, and diagnostic skills; unparsed convergence failures, conical intersections, or multireference phenomena may still necessitate expert intervention. Because LLM planning is stochastic, single runs do not quantify success-rate variance or computational cost distributions, and the present cross-model comparison spans two models and three benchmarks. Moreover, validation checks prevent unverified structures from entering mechanistic arguments, but rely on predefined mappings, vibrational modes, and single-reference diagnostics; they guarantee neither exhaustive conformational/pathway completeness nor equivalence to higher-level wavefunction theory, implicit/explicit solvation, or multireference methods. Broader evaluation will require larger reaction and spin-state benchmarks, repeated-trial statistics, ablation studies without validation checks, and quantitative accounting of human-in-the-loop interventions.

\section{Conclusions}

We have developed CoRAgent, an evidence-driven framework for autonomous reaction-mechanism investigation. Guided by structured Research Memory, an LLM proposes and iteratively revises mechanistic hypotheses, executes quantum chemical calculations through modular Scientific Skills, and automatically enforces stationary-point, connectivity, and electronic-state checks to drive candidate selection, hypothesis comparison, and follow-up calculations in a closed loop. Three complementary benchmarks validate the framework across multi-orientation concerted cycloadditions, stepwise reactions featuring shallow-well zwitterionic intermediates, and spin-state-competing radical reactions.

Chemically (in terms of M06-2X/6-31G(d,p) electronic energies $\Delta E$ relative to separated reactants), the 1,3-butadiene--propene Diels--Alder reaction proceeds via nearly synchronous concerted transition states with barriers of $19.1$ (\textit{endo}) and $19.5~\kcal$ (\textit{exo}), favoring \textit{endo} by $0.46~\kcal$ ($0.4~\kcal$ in free energy). The BF$_3$-activated benzofuran-3-carbaldehyde cycloaddition follows a stepwise mechanism via a closed-shell zwitterionic intermediate consistently across M06-2X, B3LYP, and B3LYP-D3, while the highest-energy transition state shifts from TS1 to TS2 depending on the functional on both electronic and free-energy surfaces. For the $\beta$-keto carbon radical reacting with $\HOtwo$, triplet HAT proceeds through a $-8.6~\kcal$ prereaction complex and a $1.8~\kcal$ local barrier (submerged TS at $-6.9~\kcal$; separated products at $-57.7~\kcal$; apparent 298.15~K $\Delta G^\ddagger = 3.6~\kcal$), whereas singlet ROOH is thermodynamically preferred ($\Delta E = -80.3~\kcal$, $\Delta G = -61.2~\kcal$); resolving their kinetic competition awaits determination of the singlet coupling transition state, which may require multireference or spin-projected treatments.

Future work will extend CoRAgent along three directions: incorporating automated solvation models and high-level single-point energy workflows into Research Memory to resolve functional-sensitive barriers such as DA002; conducting multi-replicate benchmarking to quantify planning stability and human-intervention rates; and extending multi-spin-state exploration to minimum-energy crossing point (MECP) localization and kinetic rate-constant evaluation.

\section*{Data and Software Availability}
\noindent
The CoRAgent source code is openly available at \url{https://github.com/iawnix/coragent}. Representative computational inputs, Cartesian coordinates, and thermochemical data supporting this study are provided in the Supporting Information, and additional raw outputs are available from the corresponding authors upon reasonable request.

\section*{Supporting Information}
\noindent
The Supporting Information is appended below and includes: initial research prompts for the six runs (Section~S1); molecular definitions, atom mappings, and derived geometries (Section~S2); computational settings and software versions (Section~S3, Table~S1); validation records, IRC and relaxed-scan energy profiles, and 2D constrained potential energy surface scans (Section~S4, Table~S2, Figures~S1--S3); electronic-structure analysis of the DA002 intermediate (Figure~S4); absolute/relative energies, imaginary frequencies, and key geometric parameters of all stationary points (Section~S5, Tables~S3--S7); and the initial input Cartesian coordinates provided for DA002 (Section~S6).

\section*{Author Information}
\noindent
\textbf{Corresponding Authors}\\
Lianrui Hu --- Shanghai Engineering Research Center of Molecular Therapeutics and New Drug Development, Shanghai Frontiers Science Center of Molecule Intelligent Syntheses, School of Chemistry and Molecular Engineering, East China Normal University, Shanghai 200062, China; ORCID: \href{https://orcid.org/0000-0002-4044-5640}{0000-0002-4044-5640}; Email: \href{mailto:lrhu@chem.ecnu.edu.cn}{lrhu@chem.ecnu.edu.cn}.\\[0.4em]
Xiao He --- Shanghai Engineering Research Center of Molecular Therapeutics and New Drug Development, Shanghai Frontiers Science Center of Molecule Intelligent Syntheses, School of Chemistry and Molecular Engineering, East China Normal University, Shanghai 200062, China; Anhui Provincial Key Laboratory of Advanced Catalysis and Energy Materials, Anhui Ultra High Molecular Weight Polyethylene Fiber Engineering Research Center, School of Chemistry and Chemical Engineering, Anqing Normal University, Anqing 246133, China; New York University--East China Normal University Center for Computational Chemistry, New York University Shanghai, Shanghai 200062, China; ORCID: \href{https://orcid.org/0000-0002-4199-8175}{0000-0002-4199-8175}; Email: \href{mailto:xiaohe@phy.ecnu.edu.cn}{xiaohe@phy.ecnu.edu.cn}.

\section*{Acknowledgments}
\noindent
This work was supported by the National Natural Science Foundation of China (Grant Nos. 22673035 to L.H., and 22633005, 92477103, and 22273023 to X.H.), the Shanghai Municipal Science and Technology Commission (Grant No. 25511102400), the Shanghai Municipal Commission of Economy and Informatization (Grant No. 2026-GZL-RGZN-01015), the Advanced Materials--National Science and Technology Major Project (Grant No. 2026ZD0623702), the Shanghai Frontiers Science Center of Molecule Intelligent Syntheses, and the Fundamental Research Funds for the Central Universities. We also acknowledge the Supercomputer Center of East China Normal University (ECNU Multifunctional Platform for Innovation 001) for providing computational resources.

\section*{TOC Graphic}
\noindent\begin{minipage}{\textwidth}
\centering
  \includegraphics[width=0.54\textwidth]{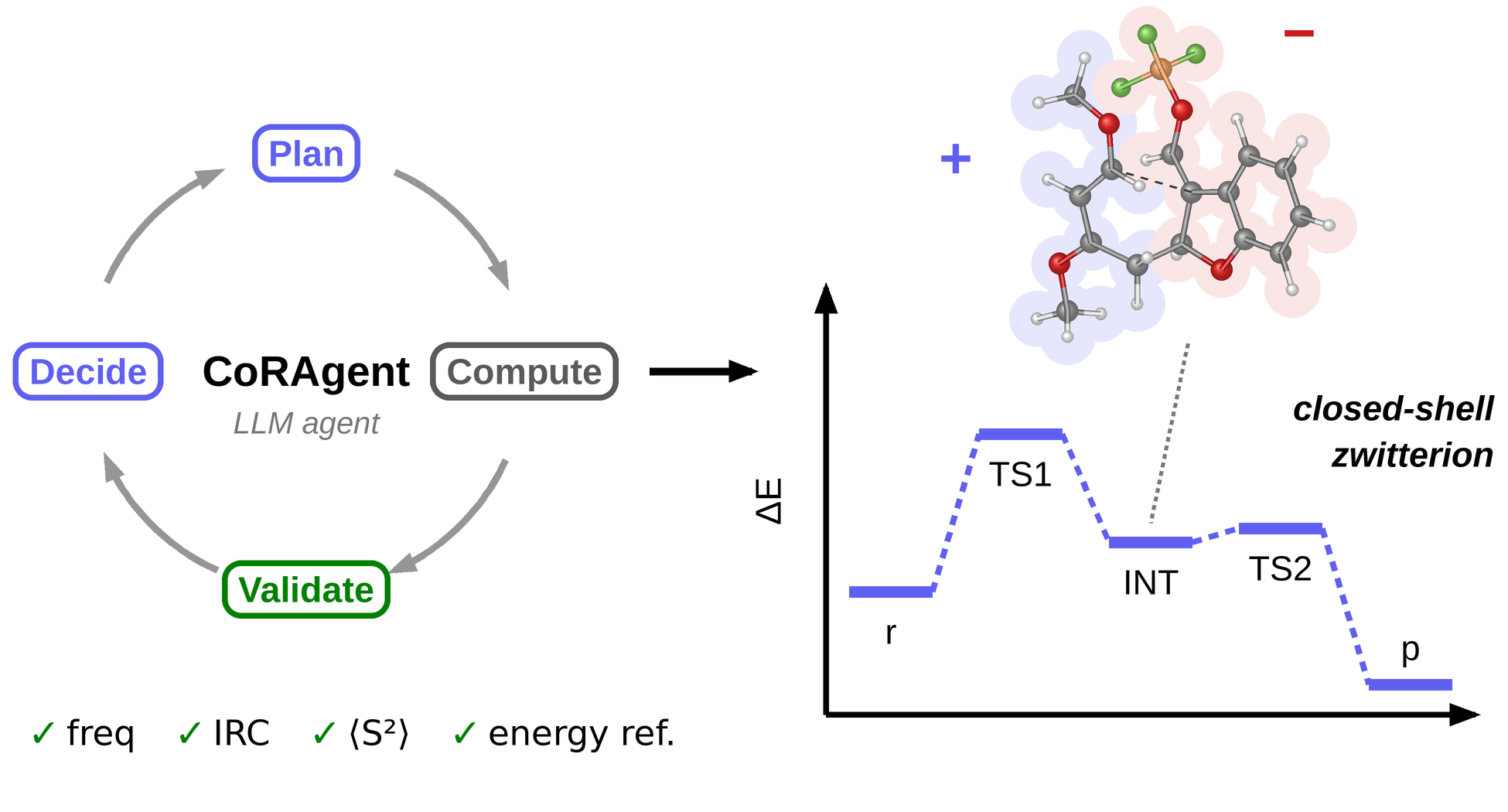}\\[0.25em]
  {\small\itshape For Table of Contents Only}
\end{minipage}


\clearpage
\setcounter{section}{0}
\setcounter{figure}{0}
\setcounter{table}{0}
\renewcommand{\thesection}{S\arabic{section}}
\renewcommand{\thefigure}{S\arabic{figure}}
\renewcommand{\thetable}{S\arabic{table}}
\renewcommand{\theHsection}{S\arabic{section}}
\renewcommand{\theHfigure}{S\arabic{figure}}
\renewcommand{\theHtable}{S\arabic{table}}

\begin{center}
  \rule{\textwidth}{1.0pt}\par
  \vspace{0.55em}
  {\Large\bfseries Supporting Information\par}
  \vspace{0.35em}
  {\large\bfseries CoRAgent: Evidence-Driven Transition-State Search and Mechanistic Inference\par}
  \vspace{0.4em}
  {\normalsize
    Jihang~Zhai\textsuperscript{1}, Yuhao~Chen\textsuperscript{1}, Danyang~Xiong\textsuperscript{1}, Yueqing~Zhang\textsuperscript{1}, Yaru~Shi\textsuperscript{1}, Lianrui~Hu\textsuperscript{1,*}, and Xiao~He\textsuperscript{1,2,3,*}\par}
  \vspace{0.25em}
  {\footnotesize
    \textsuperscript{*}Email: \href{mailto:lrhu@chem.ecnu.edu.cn}{lrhu@chem.ecnu.edu.cn} (L.H.); \href{mailto:xiaohe@phy.ecnu.edu.cn}{xiaohe@phy.ecnu.edu.cn} (X.H.)\par}
  \vspace{0.45em}
  \rule{\textwidth}{0.5pt}\par
\end{center}
\vspace{0.3em}

\section{Initial Research Prompts}

The original research prompts submitted to CoRAgent were written in Chinese; faithful English translations for the three benchmark cases (six independent runs, with identical prompts given to both LLM models in each case) are provided below.

\subsection{DA001 (GPT-6 Astra and DeepSeek v4 Pro)}
\begin{quote}\small
\textbf{Task:} Investigate the reaction mechanism of \texttt{C=CC=C} + \texttt{C=CC} $\to$ \texttt{CC1CCC=CC1}. Examine low-energy reactant conformers, reactive conformers, and distinct approach orientations; identify possible product stereoisomers, compare competing pathways, determine the kinetically favored pathway, and distinguish the kinetic product from the thermodynamically most stable product.

\textbf{Computational settings:} Use M06-2X with 6-31G** for DFT calculations; allocate up to 12 CPU cores for Gaussian/xTB/QBICS jobs. xTB and CREST may be used for conformer screening, while final key structures and free energies used for comparison must be evaluated at the specified DFT level.

\textbf{Acceptance criteria:} Establish explicit atom mappings across reactants, candidate products, and pathways. Locate relevant transition states and verify via frequency analysis that each TS has exactly one imaginary frequency corresponding to the target reaction coordinate and that all minima have zero imaginary frequencies. Run bidirectional IRC calculations for each key TS and optimize both endpoints to confirm connected reactants, reactant complexes, intermediates, or products. If a stepwise mechanism is discovered, validate every elementary step and intermediate; mark any unfinished steps explicitly rather than treating partial paths as complete mechanisms. Report free energies uniformly relative to separated reactants, together with local barriers relative to precursors for stepwise pathways. Summarize activation free energies, reaction free energies, pathway evidence, structural/conformational effects, search scope, and uncertainties.
\end{quote}

\subsection{DA002 (GPT-6 Astra and GPT-5.6 sol)}
\begin{quote}\small\emergencystretch=1.5em
\textbf{Task:} Investigate the stepwise cycloaddition pathway between the BF$_3$-coordinated benzofuran-3-carbaldehyde adduct and 1,3-dimethoxybutadiene forming $(1R,4aR,9bS)$-1,3-dimethoxy-\allowbreak 1,4,4a,9b-\allowbreak tetrahydrodibenzo$[b,d]$\allowbreak furan-9b-carbaldehyde (noting that reactant conformations, facial attack, and \textit{endo}/\textit{exo} stereochemistry influence both mechanism and barriers).

\textbf{Computational settings:} Use M06-2X with 6-31G** for DFT calculations (default 12 cores for Gaussian and xTB).

\textbf{Attachments:} Initial Cartesian coordinates (XYZ format) for the BF$_3$--benzofuran-3-\allowbreak carbaldehyde adduct (21 atoms), 1,3-dimethoxybutadiene (18 atoms), and the target cycloadduct (39 atoms), listed in full in Section~\ref{sec:S6}.
\end{quote}

\subsection{H001 (GPT-6 Astra and GPT-5.6 sol)}
\begin{quote}\small\emergencystretch=2em
\textbf{Task:} Investigate the reaction mechanism of \texttt{[CH2]C(C)C(=O)C(C)C} + \texttt{[O]O} $\to$ \texttt{CC(C)C(=O)C(C)C} + \texttt{[O][O]}; examine relevant conformers and competing reaction pathways, identify the kinetically favored pathway, and assess thermodynamic feasibility.

\textbf{Computational settings:} Use M06-2X with 6-31G** for DFT calculations (up to 12 cores); xTB and CREST may be used for conformer screening, with final key structures and free energies computed at the DFT level.

\textbf{Acceptance criteria:} (1) Establish explicit atom mappings and appropriate electronic/spin-state settings. (2) Provide structural optimizations, frequency analyses, and necessary path verifications supporting a complete mechanism. (3) Compare competing pathways under uniform conditions and reference states, summarizing activation and reaction free energies. (4) Clearly document search scope, uncertainties, and any unresolved steps without presenting partial pathways as complete mechanisms.
\end{quote}

\section{Molecular Definitions, Atom Mappings, and Derived Geometries}

Molecular definitions fix species identity, atom ordering, net charge, spin multiplicity, and reaction mapping across each run:

\begin{itemize}[leftmargin=1.5em]\emergencystretch=1.5em
  \item \textbf{DA001 (1,3-butadiene--propene):} Defined by reaction SMILES (\texttt{C=CC=C} + \texttt{C=CC} $\to$ \texttt{CC1CCC=CC1}). Molecular graphs and atom mappings are generated from SMILES before building XYZ coordinates for reactant conformers, complexes, and \textit{endo}/\textit{exo} candidates, which are then converted to Gaussian inputs.
  \item \textbf{DA002 (BF$_3$-coordinated benzofuran-3-carbaldehyde--\allowbreak 1,3-dimethoxybutadiene):} Defined directly by three source XYZ files (21-atom BF$_3$--aldehyde adduct, 18-atom diene, 39-atom cycloadduct). Preserving original coordinates and atom ordering, full-atom mappings are established to construct reactant, TS1, INT, TS2, and product geometries. While the prompt text listed the product descriptor as $(1R,4aR,9bS)$, Cahn--Ingold--Prelog (CIP) evaluation of the supplied 3D product coordinates assigns $(1R,4aR,9bR)$; all calculations follow the supplied 3D coordinates. Atom indices referenced in the main text correspond to the GPT-6 Astra complex numbering (atoms 1--21: BF$_3$--aldehyde adduct; atoms 22--39: diene): O7 is the benzofuran ring oxygen; C8 and C9 are C2 and C3 of benzofuran; C10=O11 is the formyl group attached to C9 with B18 coordinated to O11; C22 is the unsubstituted diene terminus (C4); C23 and C25 are the methoxy-bearing diene carbons (C3 and C1), bonded to O28 and O26, respectively.
  \item \textbf{H001 ($\beta$-keto carbon radical--$\HOtwo$):} Defined by radical-annotated reaction SMILES (\texttt{[CH2]C(C)C(=O)C(C)C} + \texttt{[O]O} $\to$ \texttt{CC(C)C(=O)C(C)C} + \texttt{[O][O]}). Each reactant is initialized separately before constructing XYZ guesses for triplet HAT and nominal-singlet (broken-symmetry) C--O coupling.
\end{itemize}

\section{Computational Settings and Software Versions}

Gaussian~16 (Revision A.03) was used for all DFT optimizations, harmonic frequency analyses, IRC trajectories, and single-point energy evaluations across all three benchmarks. GFN2-xTB (6.7.1) and CREST (3.0.2) were used exclusively for low-cost screening of conformers, complex orientations, and preliminary constrained scans. Representative keywords and software versions are summarized in Table~\ref{tab:S1}.

\begin{itemize}[leftmargin=1.5em]
  \item \textbf{DA001:} M06-2X/6-31G(d,p) optimizations, frequencies, and IRC calculations; GPT-6 Astra used CREST/GFN2-xTB for conformer screening, while DeepSeek v4 Pro used 2D GFN2-xTB scans to generate TS guesses.
  \item \textbf{DA002:} GFN2-xTB/CREST for monomer conformers, complex orientations, and 2D constrained PES scans; M06-2X/6-31G(d,p) for TS1, INT, TS2, product, 2D constrained PES scans, and path verification. To benchmark against Chopin et al.\cite{chopin2009} and quantify functional and dispersion effects, the M06-2X stationary points were further re-optimized with frequencies at B3LYP/6-31G(d,p) and B3LYP-D3/6-31G(d,p), supplemented by B3LYP//M06-2X single-point calculations.
  \item \textbf{H001:} CREST/GFN2-xTB for conformer screening of $\Rrad$, RH, and ROOH; UM06-2X/6-31G(d,p) for triplet HAT, singlet C--O coupling, wavefunction stability, and $\sval$ diagnostics; restricted M06-2X for closed-shell ROOH conformers (except conformer~B tested via UM06-2X broken-symmetry guess).
\end{itemize}

\begin{table}[htbp]
  \centering
  \caption{Calculation Types, Representative Gaussian Keywords, and Software Versions$^{a}$}
  \label{tab:S1}
  \footnotesize
  \begin{tabularx}{\textwidth}{>{\raggedright\arraybackslash}p{3.4cm} >{\raggedright\arraybackslash}X >{\raggedright\arraybackslash}p{3.8cm}}
    \toprule
    Calculation Type & Representative Keywords & Purpose \\
    \midrule
    Minima opt \& freq & \texttt{M062X/6-31G** Opt=(Tight) Freq Int=UltraFine SCF=Tight NoSymm} & Reactants, complexes, intermediates, products \\
    TS optimization & \texttt{Opt=(TS,\allowbreak CalcFC,\allowbreak NoEigenTest) Freq} & DA001 TS, TS1, TS2, HAT TS \\
    Synchronous transit & \texttt{Opt=(QST2 or QST3,\allowbreak CalcFC)} & Initial TS guesses \\
    IRC & \texttt{IRC=(Forward/\allowbreak Reverse,\allowbreak CalcFC,\allowbreak MaxPoints=40--200,\allowbreak StepSize=5--20)}; LQA for DA001 & Path connectivity \\
    Constrained opt \& scan & \texttt{Opt=ModRedundant} (\texttt{B i j F} or \texttt{B i j S n $\Delta r$}) & 2D constrained PES scans, 1D relaxed scans \\
    Wavefunction stability & \texttt{Stable=Opt} (\texttt{Guess=Read} or \texttt{Guess=Mix}) & Closed-shell stability, broken-symmetry solutions \\
    Functional \& dispersion benchmark & \texttt{B3LYP/6-31G** Opt=(Tight,\allowbreak CalcFC) Freq}; \texttt{B3LYP/6-31G(d,p) EmpiricalDispersion=\allowbreak GD3} & DA002 method dependence \\
    Software versions & Gaussian 16 Rev.\ A.03; GFN2-xTB 6.7.1; CREST 3.0.2; Python 3.11.17; NumPy 2.4.6 & --- \\
    \bottomrule
  \end{tabularx}
  \vspace{0.2em}
  \parbox{\textwidth}{\footnotesize $^{a}$All Gaussian calculations were performed in the gas phase; open-shell calculations in H001 used UM06-2X.}
\end{table}

\clearpage
\section{Validation Records and Path Diagnostics}

\begin{table}[htbp]
  \centering
  \caption{Validation Records Supporting Main-Text Mechanistic Conclusions}
  \label{tab:S2}
  \footnotesize
  \begin{tabularx}{\textwidth}{>{\raggedright\arraybackslash}p{3.0cm} >{\raggedright\arraybackslash}X >{\raggedright\arraybackslash}p{4.0cm}}
    \toprule
    Case / Target & Diagnostic Outcome & Mechanistic Conclusion \\
    \midrule
    DA001; \textit{endo}/\textit{exo} TS & Single bond-forming imaginary mode (GPT-6 Astra: $514.2i$/$518.1i$; DeepSeek v4 Pro: $513.4i$/$519.0i~\cm$); closed-shell wavefunction stable & Both first-order saddle points represent nearly synchronous C--C bond formation \\
    DA001; connectivity & GPT-6 Astra: LQA-IRC reached minimum on product side and was truncated at 120 points on reactant side followed by endpoint opt; DeepSeek v4 Pro: IRC stopped at 39--45 points followed by endpoint opt & Both saddle points connect reactant complexes to 4-methylcyclohexene \\
    DA001; stepwise test & Asymmetric constrained scans relaxed to product upon release; BS diradical guesses converged to closed-shell product ($\sval = 0$) & No open-shell intermediate exists at this level \\
    DA002; candidate search & Both GFN2-xTB and M06-2X 2D constrained PES scans identify C8--C22-first valley (Figure~\ref{fig:S2}); QST2 (GPT-5.6 sol) re-located TS1 & Supports stepwise cycloaddition \\
    DA002; TS1/INT/TS2 & TS1 ($403.8i~\cm$) and TS2 ($126.8i~\cm$) each have one bond-forming imaginary mode; INT has zero imaginary frequencies & First bond formation--intermediate--ring closure \\
    DA002; connectivity & TS1: $\pm$ imaginary-mode displacement opts yielded $r$ and INT (GPT-6 Astra); TS2: bidirectional IRC reached minima in 1 step each, optimizing to INT and $p$ & Local stepwise path connectivity verified \\
    DA002; INT electronics & RM06-2X stable; BS guess collapsed to closed-shell solution; vertical triplet $+45.0~\kcal$ ($\sval = 2.04$); NPA fragment charges $\pm 0.65~e$; charge transfer, dipole, and bond lengths peak at INT (Figure~\ref{fig:S4}) & Closed-shell zwitterionic intermediate \\
    H001; triplet HAT & $797.9i~\cm$ (H-transfer mode); bidirectional IRC reached $\Rrad\cdots\text{HO}_2$ and $\text{RH}\cdots\tOtwo$; re-optimized endpoints have zero imaginary modes & Local triplet HAT connectivity verified \\
    H001; singlet coupling & BS saddle point at $1400.9i~\cm$ (H-transfer mode, $\sval = 1.01$); ROOH closed-shell minimum; $\sval$ jumps between $0$ and $0.92$ along scan & No validated coupling TS; kinetic branching ratio not reported \\
    \bottomrule
  \end{tabularx}
\end{table}

\begin{figure}[htbp]
  \centering
  \includegraphics[width=\textwidth]{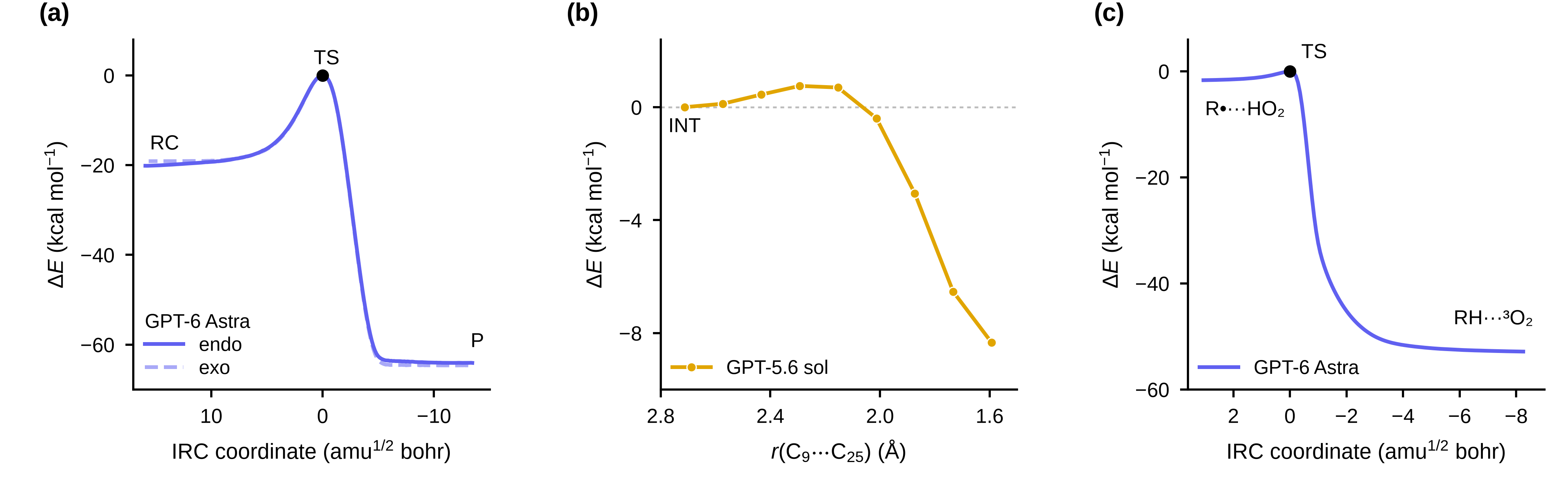}
  \caption{IRC and relaxed-scan energy profiles plotted from reactant (left) to product (right). (a) LQA-IRC curves for the DA001 \textit{endo} (solid) and \textit{exo} (dashed) transition states from GPT-6 Astra at M06-2X/6-31G(d,p), referenced to each TS; positive coordinates proceed toward the reactant complex (RC, truncated at 120 points and followed by unconstrained optimization) and negative coordinates converge to the product (P). (b) 1D M06-2X/6-31G(d,p) relaxed scan for DA002 along $r(\text{C}_9\cdots\text{C}_{25})$ starting from INT obtained by GPT-5.6 sol, referenced to INT, showing a maximum of $+0.75~\kcal$ at $2.29~\ang$ (GPT-6 Astra directly localized TS2 and verified connectivity via bidirectional IRC without running this 1D scan). (c) Bidirectional UM06-2X/6-31G(d,p) IRC curve for the H001 triplet HAT transition state from GPT-6 Astra, referenced to the TS.}
  \label{fig:S1}
\end{figure}

\begin{figure}[htbp]
  \centering
  \includegraphics[width=0.92\textwidth]{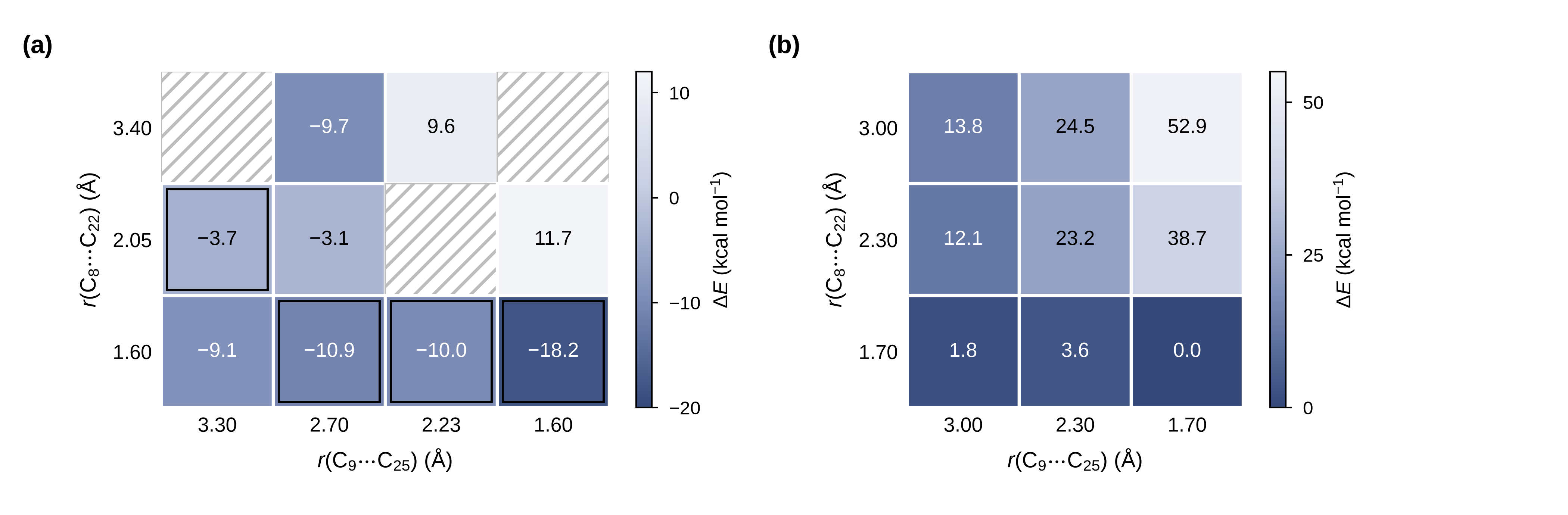}
  \caption{Two-dimensional constrained PES scans for DA002 along the forming bond distances $r(\text{C}_8\cdots\text{C}_{22})$ and $r(\text{C}_9\cdots\text{C}_{25})$. (a) M06-2X/6-31G(d,p) constrained optimizations (GPT-5.6 sol), referenced to separated $r_1 + r_2$; hatched cells denote uncomputed or unconverged points, and black boxes trace the low-energy pathway through TS1, INT, TS2, and $p$ (C8--C22 formation preceding C9--C25 closure). (b) GFN2-xTB constrained optimizations (GPT-6 Astra), referenced to the scan minimum. Both scans reveal a pronounced low-energy valley along C8--C22-first bond formation.}
  \label{fig:S2}
\end{figure}

\begin{figure}[htbp]
  \centering
  \includegraphics[width=\textwidth]{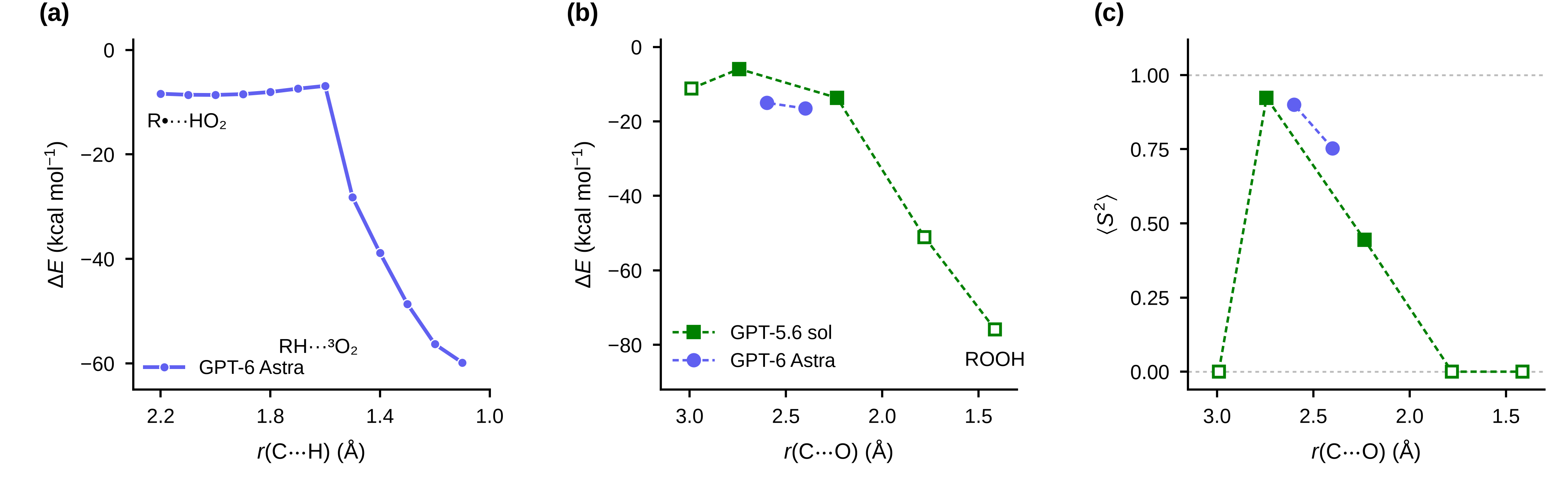}
  \caption{Relaxed and constrained scans for H001 plotted along the reaction direction. (a) Triplet UM06-2X/6-31G(d,p) relaxed scan along $r(\text{C}\cdots\text{H})$ (GPT-6 Astra). (b) Nominal-singlet broken-symmetry energies along $r(\text{C}\cdots\text{O})$ (GPT-5.6 sol: fixed-distance constrained optimizations; GPT-6 Astra: relaxed scan). (c) Corresponding $\sval$ values (before spin annihilation). Filled symbols indicate open-shell broken-symmetry solutions ($\sval > 0.1$) and open symbols indicate closed-shell solutions; dashed horizontal lines mark $\sval = 0$ and the weakly coupled diradical limit ($\approx 1.0$). All energies are referenced to separated $\Rrad + \HOtwo$.}
  \label{fig:S3}
\end{figure}

\begin{figure}[htbp]
  \centering
  \includegraphics[width=0.88\textwidth]{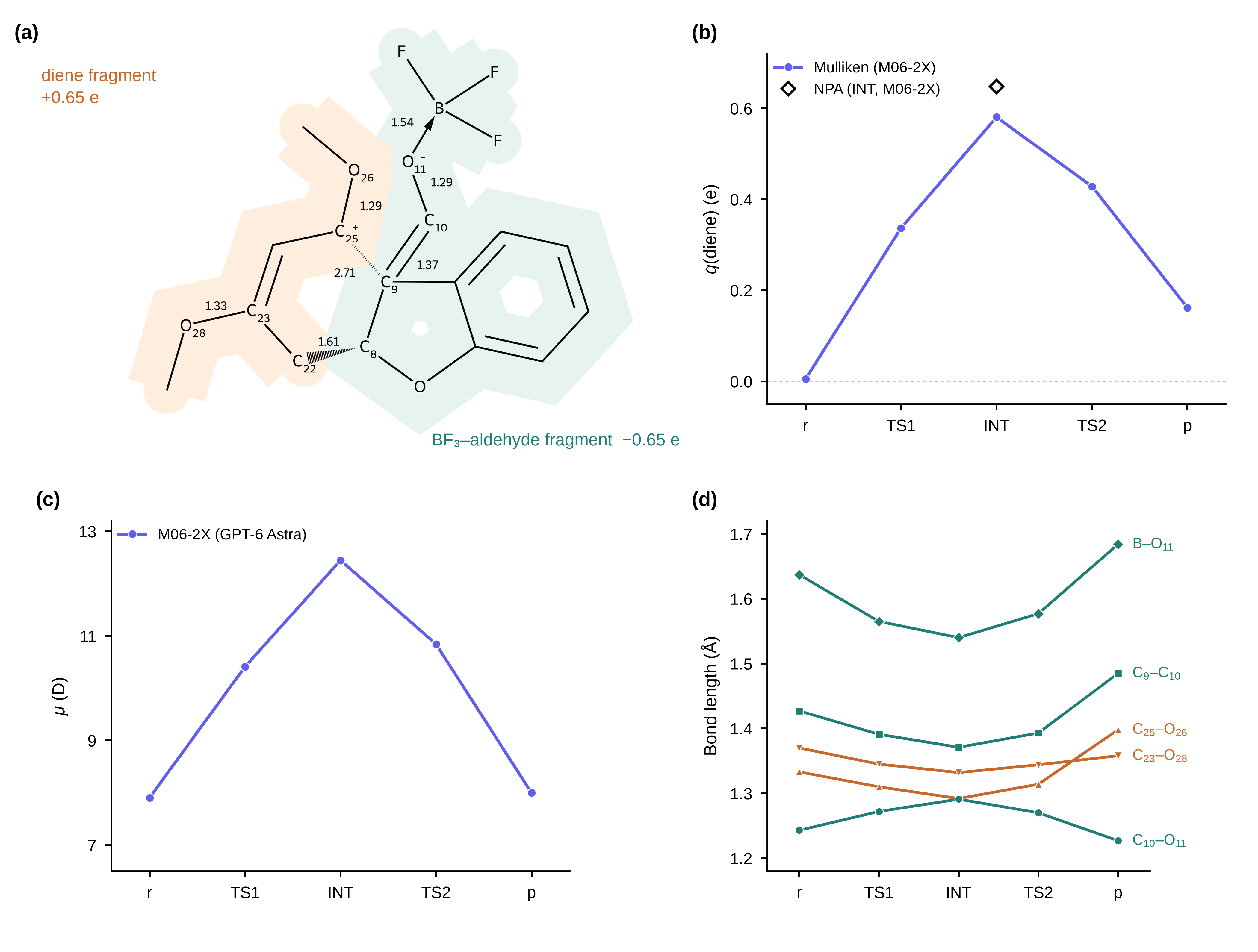}
  \caption{Electronic-structure analysis of the DA002 intermediate INT at M06-2X/6-31G(d,p) from the GPT-6 Astra run. (a) Zwitterionic resonance representation of INT (BF$_3$-coordinated enolate anion / allyl cation) with key atom indices shown as subscripts, M06-2X key bond lengths (\AA), and NPA fragment charges (teal: BF$_3$--aldehyde fragment, $-0.65~e$; orange: diene fragment, $+0.65~e$; dotted line: forming C$_9\cdots$C$_{25}$ bond). (b) Mulliken charge of the diene fragment along $r$--TS1--INT--TS2--$p$, with the open diamond marking the INT NPA value. (c) Molecular dipole moment along the pathway. (d) Evolution of key M06-2X bond lengths (teal: BF$_3$--aldehyde moiety; orange: diene moiety). Both the NPA charges and spin-state stability checks at INT (Table~\ref{tab:S2}) were executed by the GPT-6 Astra run.}
  \label{fig:S4}
\end{figure}

\FloatBarrier
\section{Energetics and Thermochemistry}

All energy tables adopt a uniform reference state, listing electronic energies, RRHO Gibbs free energies, and relative barriers. Gas-phase thermochemistry is evaluated at 298.15~K and 1~atm without a 1~M standard-state correction ($-1.89~\kcal$ for bimolecular association) or quasi-harmonic corrections. Each method is referenced to separated reactants at the identical level of theory. Table~\ref{tab:S3} compiles absolute electronic energies, absolute Gibbs free energies, relative energies, and imaginary frequencies for all key stationary points across the three cases; Tables~\ref{tab:S4}--\ref{tab:S7} present cross-model, cross-functional, geometric, and spin-diagnostic comparisons.

\begin{table}[htbp]
  \centering
  \caption{Absolute Energies, Relative Energies, and Imaginary Frequencies of Key Stationary Points Across All Three Cases$^{a}$}
  \label{tab:S3}
  \scriptsize
  \setlength{\tabcolsep}{4pt}
  \begin{tabular}{@{}llrrrrr@{}}
    \toprule
    Case & Species & \shortstack[r]{$E$ \\ (Hartree)} & \shortstack[r]{$G$ \\ (Hartree)} & \shortstack[r]{$\Delta E$ \\ ($\kcal$)} & \shortstack[r]{$\Delta G$ \\ ($\kcal$)} & \shortstack[r]{$\nu_{\text{imag}}$ \\ ($\cm$)} \\
    \midrule
    DA001 & \textit{s-trans}-1,3-butadiene & $-155.911240$ & $-155.851652$ & --- & --- & --- \\
          & \textit{gauche}-1,3-butadiene & $-155.906877$ & $-155.847435$ & $2.74$ & $2.65$ & --- \\
          & Propene & $-117.841971$ & $-117.786454$ & --- & --- & --- \\
          & RC (\textit{endo}) & $-273.755046$ & $-273.623824$ & $-1.15$ & $8.96$ & --- \\
          & TS (\textit{endo}) & $-273.722843$ & $-273.584074$ & $19.06$ & $33.91$ & $514.2i$ \\
          & Product (\textit{endo} IRC endpoint) & $-273.824966$ & $-273.680141$ & $-45.03$ & $-26.38$ & --- \\
          & RC (\textit{exo}) & $-273.753848$ & $-273.624299$ & $-0.40$ & $8.66$ & --- \\
          & TS (\textit{exo}) & $-273.722111$ & $-273.583453$ & $19.52$ & $34.30$ & $518.1i$ \\
          & Product (\textit{exo} IRC endpoint) & $-273.825136$ & $-273.680700$ & $-45.13$ & $-26.73$ & --- \\
          & Product (lowest-energy conformer) & $-273.834826$ & $-273.689276$ & $-51.21$ & $-32.11$ & --- \\
    \midrule
    DA002 & $r_1$ (BF$_3$--aldehyde adduct) & $-821.282577$ & $-821.178676$ & --- & --- & --- \\
          & $r_2$ (1,3-dimethoxybutadiene) & $-384.874328$ & $-384.753662$ & --- & --- & --- \\
          & $r$ (reactant complex) & $-1206.178891$ & $-1205.931104$ & $-13.80$ & $0.77$ & --- \\
          & TS1 & $-1206.164193$ & $-1205.913349$ & $-4.57$ & $11.92$ & $403.8i$ \\
          & INT & $-1206.174286$ & $-1205.921291$ & $-10.91$ & $6.93$ & --- \\
          & TS2 & $-1206.172981$ & $-1205.918890$ & $-10.09$ & $8.44$ & $126.8i$ \\
          & $p$ (product) & $-1206.187586$ & $-1205.935983$ & $-19.25$ & $-2.29$ & --- \\
    \midrule
    H001  & $\Rrad$ (reactant) & $-349.576792$ & $-349.427782$ & --- & --- & --- \\
          & $\HOtwo$ (reactant) & $-150.837398$ & $-150.844912$ & --- & --- & --- \\
          & $\Rrad\cdots\text{HO}_2$ complex (triplet) & $-500.427951$ & $-500.267127$ & $-8.64$ & $3.49$ & --- \\
          & HAT TS (triplet) & $-500.425141$ & $-500.267017$ & $-6.87$ & $3.56$ & $797.9i$ \\
          & $\text{RH}\cdots\tOtwo$ complex (triplet) & $-500.509766$ & $-500.349382$ & $-59.97$ & $-48.12$ & --- \\
          & RH (separated product) & $-350.248069$ & $-350.084037$ & --- & --- & --- \\
          & $\tOtwo$ (separated product) & $-150.258137$ & $-150.274016$ & --- & --- & --- \\
          & Separated $\text{RH} + \tOtwo$ & $-500.506205$ & $-500.358053$ & $-57.74$ & $-53.56$ & --- \\
          & BS saddle point (nominal singlet) & $-500.420761$ & $-500.262293$ & $-4.12$ & $6.53$ & $1400.9i$ \\
          & ROOH (lowest conformer A, singlet) & $-500.542158$ & $-500.370282$ & $-80.30$ & $-61.24$ & --- \\
    \bottomrule
  \end{tabular}
  \vspace{0.2em}
  \parbox{\textwidth}{\footnotesize $^{a}$All entries from GPT-6 Astra gas-phase (U)M06-2X/6-31G(d,p) calculations (298.15~K, 1~atm, RRHO). Relative energies $\Delta E$ and $\Delta G$ are referenced to separated reactants (DA001: \textit{s-trans}-1,3-butadiene + propene; DA002: $r_1 + r_2$; H001: $\Rrad + \HOtwo$); for \textit{gauche}-1,3-butadiene in DA001, $\Delta E$ and $\Delta G$ are relative to \textit{s-trans}-1,3-butadiene.}
\end{table}

\begin{table}[htbp]
  \centering
  \caption{Imaginary Frequencies, Forming C$\cdots$C Distances, Relative Electronic Energies, and Gibbs Free Energies for DA001 Stationary Points$^{a}$}
  \label{tab:S4}
  \scriptsize
  \setlength{\tabcolsep}{3.5pt}
  \begin{tabular}{@{}lccccc@{}}
    \toprule
    Species & \shortstack{$\nu_{\text{imag}}$ \\ ($\cm$)} & \shortstack{Forming C$\cdots$C \\ (\AA)} & \shortstack{$\Delta E$ \\ (rel.\ sep.)$^{c}$} & \shortstack{$\Delta G$ \\ (rel.\ RC)$^{b}$} & \shortstack{$\Delta G$ \\ (rel.\ sep.)$^{c}$} \\
    \midrule
    \textit{s-trans}-butadiene + propene & --- & --- & $0.00$ / $0.00$ & --- & $0.00$ / $0.00$ \\
    \textit{gauche}-butadiene + propene & --- & --- & $2.74$ / $2.74$ & --- & $2.65$ / $2.62$ \\
    RC (\textit{endo}) & --- & --- & $-1.15$ / $-1.15$ & $0.00$ / $0.00$ & $8.96$ / $8.96$ \\
    TS (\textit{endo}) & $514.2i$ / $513.4i$ & $2.24, 2.28$ / $2.25, 2.28$ & $19.06$ / $19.06$ & $24.94$ / $24.91$ & $33.91$ / $33.87$ \\
    Product (\textit{endo} IRC) & --- & --- & $-45.03$ / $-45.02$ & $-35.34$ / $-35.43$ & $-26.38$ / $-26.47$ \\
    RC (\textit{exo}) & --- & --- & $-0.40$ / $-0.40$ & $0.00$ / $0.00$ & $8.66$ / $8.79$ \\
    TS (\textit{exo}) & $518.1i$ / $519.0i$ & $2.22, 2.30$ / $2.22, 2.30$ & $19.52$ / $19.52$ & $25.63$ / $25.46$ & $34.30$ / $34.25$ \\
    Product (\textit{exo} IRC) & --- & --- & $-45.13$ / $-45.13$ & $-35.39$ / $-35.59$ & $-26.73$ / $-26.80$ \\
    Product (lowest conformer) & --- & --- & $-51.21$ / $-50.59$ & --- & $-32.11$ / $-31.16$ \\
    \bottomrule
  \end{tabular}
  \vspace{0.2em}
  \parbox{\textwidth}{\footnotesize $^{a}$M06-2X/6-31G(d,p), 298.15~K, 1~atm; energies in $\kcal$; values reported as GPT-6 Astra / DeepSeek v4 Pro. $^{b}$Referenced to each pathway's IRC-endpoint reactant complex. $^{c}$Referenced to separated \textit{s-trans}-1,3-butadiene + propene; the lowest-energy product conformers were located independently by each run and represent distinct local conformers.}
\end{table}

\begin{table}[htbp]
  \centering
  \caption{Relative Energies ($\Delta E / \Delta G$) of DA002 Stationary Points Across Density Functionals and Models$^{a}$}
  \label{tab:S5}
  \scriptsize
  \setlength{\tabcolsep}{4pt}
  \begin{tabular}{@{}lcccccc@{}}
    \toprule
    State & \shortstack{M06-2X \\ (GPT-6 Astra)} & \shortstack{M06-2X \\ (GPT-5.6 sol)} & B3LYP$^{b}$ & B3LYP-D3$^{b}$ & \shortstack{B3LYP// \\ M06-2X$^{c}$} & \shortstack{Chopin \\ et al.$^{d}$} \\
    \midrule
    $r$  & $-13.80$ / $0.77$ & $-13.81$ / $0.86$ & $-9.08$ / $2.99$ & $-16.34$ / $-3.23$ & $-1.55$ & $-7.78$ \\
    TS1  & $-4.57$ / $11.92$ & $-4.58$ / $11.91$ & $2.52$ / $18.62$ & $-9.20$ / $7.60$ & $4.02$ & $2.48$ \\
    INT  & $-10.91$ / $6.93$ & $-10.89$ / $6.73$ & $-2.38$ / $15.30$ & $-14.48$ / $3.87$ & $-0.74$ & $-2.39$ \\
    TS2  & $-10.09$ / $8.44$ & $-10.10$ / $8.66$ & $3.37$ / $21.36$ & $-9.01$ / $9.51$ & $3.37$ & $3.33$ \\
    $p$  & $-19.25$ / $-2.29$ & $-19.32$ / $-2.32$ & $-1.27$ / $14.49$ & $-12.87$ / $5.44$ & $-0.67$ & $-1.39$ \\
    \bottomrule
  \end{tabular}
  \vspace{0.2em}
  \parbox{\textwidth}{\footnotesize $^{a}$In $\kcal$, referenced to separated $r_1 + r_2$ at each method with the 6-31G(d,p) basis set; first four columns show $\Delta E / \Delta G$ (298.15~K, 1~atm). $^{b}$Re-optimized with frequency calculations starting from GPT-6 Astra M06-2X geometries; B3LYP-D3 product $p$ exhibits one small residual frequency of $7.3i~\cm$. $^{c}$B3LYP single-point electronic energies at M06-2X geometries. $^{d}$Electronic energies from Chopin et al.\cite{chopin2009}}
\end{table}

\begin{table}[htbp]
  \centering
  \caption{Key Forming Bond Distances and Imaginary Frequencies for DA002 Stationary Points$^{a}$}
  \label{tab:S6}
  \scriptsize
  \begin{tabular}{llccc}
    \toprule
    State & Method & C8$\cdots$C22 (\AA) & C9$\cdots$C25 (\AA) & $\nu_{\text{imag}}$ ($\cm$) \\
    \midrule
    TS1 & M06-2X   & $2.050$ & $3.010$ & $403.8i$ \\
        & B3LYP    & $2.062$ & $3.243$ & $343.2i$ \\
        & B3LYP-D3 & $2.058$ & $3.086$ & $348.6i$ \\
    INT & M06-2X   & $1.606$ & $2.713$ & --- \\
        & B3LYP    & $1.625$ & $2.974$ & --- \\
        & B3LYP-D3 & $1.620$ & $2.869$ & --- \\
    TS2 & M06-2X   & $1.575$ & $2.228$ & $126.8i$ \\
        & B3LYP    & $1.570$ & $2.071$ & $219.9i$ \\
        & B3LYP-D3 & $1.565$ & $2.027$ & $264.8i$ \\
    $p$ & M06-2X   & $1.536$ & $1.604$ & --- \\
        & B3LYP    & $1.543$ & $1.627$ & --- \\
        & B3LYP-D3 & $1.542$ & $1.631$ & $7.3i$ \\
    \bottomrule
  \end{tabular}
  \vspace{0.2em}
  \parbox{\textwidth}{\footnotesize $^{a}$Based on GPT-6 Astra geometries. GPT-5.6 sol M06-2X structures agree within $0.005~\ang$ in forming bond lengths, with imaginary frequencies of $403.0i$ (TS1) and $123.6i~\cm$ (TS2).}
\end{table}

\begin{table}[htbp]
  \centering
  \caption{Relative Energies, Imaginary Frequencies, and Spin Diagnostics for H001 Species$^{a}$}
  \label{tab:S7}
  \scriptsize
  \begin{tabular}{llccrr}
    \toprule
    Species & Spin State & $\nu_{\text{imag}}$ ($\cm$) & $\sval^{b}$ & $\Delta E$ & $\Delta G^{c}$ \\
    \midrule
    $\Rrad\cdots\text{HO}_2$ complex & Triplet & --- & $2.010$ & $-8.64$ & $3.49$ \\
    HAT TS & Triplet & $797.9i$ & $2.014$ & $-6.87$ & $3.56$ \\
    $\text{RH}\cdots\tOtwo$ complex & Triplet & --- & $2.010$ & $-59.97$ & $-48.12$ \\
    Separated $\text{RH} + \tOtwo$ & Singlet + triplet & --- & --- & $-57.74$ & $-53.56$ \\
    Broken-symmetry saddle point & Nominal singlet & $1400.9i$ & $1.012$ & $-4.12$ & $6.53$ \\
    ROOH conformer A & Singlet & --- & --- & $-80.30$ & $-61.24$ \\
    ROOH conformer B (UM06-2X, BS guess) & Singlet & --- & $0.000$ & $-79.72$ & $-60.62$ \\
    ROOH conformer C & Singlet & --- & --- & $-79.13$ & $-60.33$ \\
    ROOH conformer D & Singlet & --- & --- & $-78.73$ & $-60.03$ \\
    ROOH conformer E & Singlet & --- & --- & $-78.72$ & $-60.20$ \\
    \bottomrule
  \end{tabular}
  \vspace{0.2em}
  \parbox{\textwidth}{\footnotesize $^{a}$M06-2X/6-31G(d,p), GPT-6 Astra geometries; open-shell species and the BS saddle point used UM06-2X, ROOH conformers A and C--E used restricted M06-2X (no $\sval$), and conformer B used UM06-2X from a broken-symmetry guess. Energies in $\kcal$ relative to separated $\Rrad + \HOtwo$. The GPT-5.6 sol HAT TS has an imaginary frequency of $805.5i~\cm$. $^{b}$Before spin annihilation; no spin-projection correction applied. $^{c}$RRHO Gibbs free energy at 298.15~K and 1~atm.}
\end{table}

\clearpage
\section{Initial Input Cartesian Coordinates for DA002}
\label{sec:S6}

The three initial Cartesian coordinate blocks (in \AA, standard XYZ format) attached to the DA002 research prompt (Section~S1.2, identical for both GPT-6 Astra and GPT-5.6 sol runs) are reproduced verbatim below, preserving the original atom ordering used to establish the full-atom mappings described in Section~S2.

\vspace{0.5em}
\noindent
\begin{minipage}[t]{0.485\textwidth}
\textbf{1. BF$_3$--benzofuran-3-carbaldehyde adduct (21 atoms)}
\vspace{-0.3em}
{\scriptsize\setstretch{1.02}
\begin{verbatim}
21
BF3-benzofuran-3-carbaldehyde adduct
C   0.965022  -0.297787  -0.461605
C  -0.091518  -0.181268   0.449594
C   0.194272   0.010825   1.807686
C   1.475132   0.096416   2.331548
C   2.514707  -0.021661   1.409166
C   2.262370  -0.215082   0.038624
O  -0.986120   0.100658   2.535338
C  -1.993106  -0.031033   1.658675
C  -1.543181  -0.206361   0.369523
C  -2.400150  -0.371986  -0.759935
O  -1.950675  -0.531036  -1.911919
H   1.649964   0.245563   3.390695
H   3.540630   0.037058   1.758109
H   3.101062  -0.301834  -0.644652
H   0.770110  -0.447046  -1.516943
H  -2.992118   0.016163   2.069224
H  -3.486721  -0.360253  -0.618280
B  -3.009182  -0.728434  -3.225177
F  -2.673004   0.315123  -4.021825
F  -2.675294  -1.962121  -3.676982
F  -4.251166  -0.639779  -2.647219
\end{verbatim}}
\vspace{0.5em}
\textbf{2. 1,3-Dimethoxybutadiene (18 atoms)}
\vspace{-0.3em}
{\scriptsize\setstretch{1.02}
\begin{verbatim}
18
1,3-dimethoxybutadiene
C   0.042093  -0.247984   0.149593
C   0.036158  -0.112936   1.491021
C  -1.095421  -0.347365   2.393500
C  -2.383315  -0.246780   2.018120
O  -3.499172  -0.477748   2.796544
C  -3.299601  -0.891367   4.177264
O   1.150838   0.269124   2.248098
C   2.402213   0.500796   1.555212
H   0.899171  -0.011635  -0.466304
H  -0.837057  -0.614516  -0.363973
H  -0.819921  -0.579837   3.416123
H  -2.689685   0.046640   1.021274
H   3.127566   0.730873   2.335100
H   2.716098  -0.391919   1.000585
H   2.319820   1.346941   0.862662
H  -4.299471  -1.036320   4.583287
H  -2.732163  -1.828091   4.224477
H  -2.772389  -0.115187   4.743782
\end{verbatim}}
\end{minipage}\hfill
\begin{minipage}[t]{0.485\textwidth}
\textbf{3. Target cycloadduct (39 atoms)}
\vspace{-0.3em}
{\scriptsize\setstretch{1.02}
\begin{verbatim}
39
Target cycloadduct (CIP: 1R,4aR,9bR)
C   1.639589   1.747067  -1.418975
C   1.446271   0.368975  -0.581806
C   2.274230   0.389392   0.752145
C   2.922288   1.750014   1.081406
C   3.656521   2.279431  -0.126133
C   3.052796   2.255083  -1.321985
C   0.035314   0.190647  -0.073162
C   0.090715   0.006448   1.307647
O   1.365990   0.029876   1.813423
C  -1.190073   0.191048  -0.732067
C  -2.352554   0.001363   0.023200
C  -2.277497  -0.187388   1.407118
C  -1.049892  -0.186670   2.077373
C   1.911083  -0.733592  -1.472975
O   1.138476  -1.397890  -2.166527
B   1.742242  -2.476941  -3.369389
F   3.098824  -2.382782  -3.207941
O   4.961046   2.679129  -0.021281
C   5.270481   3.621977   1.004906
O   1.096240   1.640210  -2.710880
C   1.956065   1.277923  -3.792926
F   1.258965  -1.887379  -4.492744
F   1.189175  -3.654015  -3.012728
H  -0.979886  -0.330574   3.149711
H  -3.189398  -0.337017   1.977537
H  -3.318887  -0.004516  -0.470319
H  -1.234639   0.332700  -1.805825
H   0.960206   2.430674  -0.893878
H   2.739973   0.569190  -3.501813
H   2.434530   2.164275  -4.226841
H   1.328403   0.793926  -4.541321
H   3.559601   2.633866  -2.201382
H   4.727025   4.562765   0.852969
H   5.048333   3.237134   2.007209
H   6.342602   3.808327   0.930295
H   3.586767   1.618304   1.937981
H   2.124415   2.437765   1.390721
H   3.061583  -0.371371   0.733642
H   2.990057  -0.921535  -1.560814
\end{verbatim}}
\end{minipage}

\end{document}